\pdfoutput=1
\documentclass[twoside,11pt]{article}

\usepackage{amsmath,mathtools,booktabs,microtype}
\usepackage[preprint]{jmlr2e}

\newcommand{\E}{\mathbb E}
\newcommand{\Prb}{\mathbb P}
\newcommand{\PT}{\mathcal P_T}
\newcommand{\PN}{\mathcal P_{T^\perp}}
\newcommand{\op}{\mathrm{op}}
\newcommand{\tr}{\operatorname{tr}}
\newcommand{\rows}{\operatorname{row}_2}
\newcommand{\cols}{\operatorname{col}_2}

\AtEndDocument{\label{LastPage}}
\jmlrheading{27}{2026}{1--\pageref{LastPage}}{12/26}{}{26-0000}{Hao Yan, Yuhang Cao, Yao Tong, Qiaosheng Zhang, Chaochao Lu, Xia Hu, and Bowen Zhou}
\ShortHeadings{Order-Optimal Matrix Completion via Nuclear Norm Minimization}{Yan et al.}
\firstpageno{1}

\begin{document}

\title{Achieving Order-Optimal Matrix Completion via Nuclear Norm Minimization}

\author{\centering
  \name Hao Yan\hspace{1.8em}%
  \name Yuhang Cao\hspace{1.8em}%
  \name Yao Tong\hspace{1.8em}%
  \name Qiaosheng Zhang\\[0.5ex]
  \name Chaochao Lu\hspace{1.8em}%
  \name Xia Hu\hspace{1.8em}%
  \name Bowen Zhou\\[1.0ex]
  \addr Shanghai Artificial Intelligence Laboratory\\[0.6ex]
  {\normalfont\small\{\texttt{yanhao, caoyuhang1, tongyao, zhangqiaosheng, luchaochao, huxia, zbw}\}\texttt{@pjlab.org.cn}}\endgraf}

\editor{}

\maketitle

\begin{abstract}%
Low-rank matrix completion seeks to recover an unknown \(n\times n\) matrix \(M\) of rank \(r\) from a small random sample of its entries. Exact recovery is impossible in general unless the singular spaces of \(M\) are spread out across coordinates, as measured by the coherence \(\mu\) of its row and column spaces. For nuclear norm minimization, the standard convex relaxation, the sharpest previous guarantees under standard incoherence alone required \(O(\mu nr\log n\log(2\mu r))\) observations, leaving a logarithmic gap above the \(\Omega(\mu nr\log n)\) information-theoretic lower bound in the sparse regime whenever the rank grows with the dimension. We close this gap by showing that this convex program recovers any fixed matrix \(M\) exactly with high probability from \(O(\mu nr\log n)\) observations under the same incoherence condition, across the full range \(\mu r\le n\) and with no condition on the nonzero singular values. Our proof constructs a full-sample dual certificate as a truncated sum of distinct-label U-statistics, represents each degree-\(k\) component via an auxiliary random permutation into \(k\) disjoint batches from the same sample, and pairs the resulting batch size with a moment order inversely proportional to \(k\). As a complementary result, we show that the same order of random observations uniquely identifies a fixed rank-\(r\) matrix among all matrices of rank at most \(r\) over any finite field, under a field-free analogue of incoherence and with constants independent of the field size and characteristic. The argument is purely algebraic and extends to arbitrary fields.
\end{abstract}


\section{Introduction}\label{sec:intro}

Matrix completion asks how to reconstruct an unknown \(n\times n\) matrix \(M\) of low rank \(r\ll n\) after observing only a small random subset of its entries. Low-rank structure arises naturally when high-dimensional observations are governed by a small number of latent factors, as in collaborative filtering and recommendation systems \citep{srebro2005}, structure-from-motion under occlusion in computer vision \citep[Sec.~1.1]{caicandesshen2010}, sensor network localization from partial distances, and factor estimation \citep{candesrecht,candestao}. Without structural assumptions on \(M\), filling in missing entries is ill-posed, whereas a rank-\(r\) matrix lies on a determinantal variety of dimension \(2nr-r^2\) and thus requires at least \(2nr-r^2\) scalar observations to determine a generic instance without additional structural priors. A fundamental theoretical question is how many randomly observed entries suffice to recover \(M\) exactly through a tractable optimization procedure.

In principle, \(M\) is uniquely determined whenever it is the sole solution to \(\min_X\operatorname{rank}(X)\) subject to agreement on the observed entries. Because combinatorial rank minimization is NP-hard in general, the standard convex relaxation replaces \(\operatorname{rank}(X)\) by the nuclear (or trace) norm \(\|X\|_*=\sum_i\sigma_i(X)\), its convex envelope on the spectral-norm unit ball \(\{X\in\mathbb R^{n\times n}:\|X\|_{\op}\le1\}\) \citep{fazelhindiboyd2001,fazel2002}, leading to the semidefinite program
\begin{equation}\label{eq:program}
  \min_{X\in\mathbb R^{n\times n}}\|X\|_*\quad\text{subject to}\quad X_{ij}=M_{ij}\ \text{at all observed positions},
\end{equation}
which can be approximated via Frobenius-regularized formulations solved by scalable first-order singular-value thresholding algorithms \citep{caicandesshen2010}. Under uniform random sampling, recovery also requires that the singular spaces of \(M\) not concentrate on a few coordinates (such as \(M=e_1e_1^\top\)), formalized by bounding the row- and column-space coherence by \(\mu\) (defined in Sec.~\ref{sec:prelim}). Even then, an additional logarithmic factor pushes the required sample size strictly above \(2nr-r^2\) \citep[Sec.~2]{candestao}: for a flat rank-one matrix \(M=uv^\top\) with \(|u_i|=|v_j|=1/\sqrt n\), roughly \(n\log n\) draws are needed merely to observe at least one entry in every row and resolve coordinate signs, while at higher rank \(r\) a singular direction supported on \(n/(\mu r)\) coordinates creates the same ambiguity on a smaller set of informative entries, raising the sample requirement on such block-localized instances to order \(\mu nr\log n\) in the sparse regime.

This raises a concrete question for convex relaxation: under standard subspace incoherence \(\mu\) alone, how many random observations does nuclear norm minimization \eqref{eq:program} require when the rank \(r\) is allowed to grow with \(n\)? As emphasized by \citet[Sec.~1.4]{candestao}, there is \emph{a priori} little reason to expect convex relaxation of an NP-hard objective to succeed near this \(\mu nr\log n\) threshold. Prior analyses under standard incoherence alone established exact recovery from \(O(\mu nr\log^2 n)\) observations \citep[Thm.~1]{chen} and subsequently from \(O(\mu nr\log n\log(2\mu r))\) observations \citep[Thm.~2]{dingchen}. When \(\mu r=O(1)\), the bound of \citet{dingchen} already reduces to \(O(\mu nr\log n)\), whereas when the rank grows polynomially as \(r\asymp n^\alpha\) (\(0<\alpha<1\)) the extra factor \(\log(2\mu r)\) reverts to order \(\log n\), leaving a logarithmic gap above the \(\Omega(\mu nr\log n)\) lower bound in the sparse regime. The present paper closes this gap, showing that \eqref{eq:program} achieves order-optimal \(O(\mu nr\log n)\) exact recovery under standard incoherence alone.

Specifically, we prove that under standard row- and column-space incoherence alone, nuclear norm minimization \eqref{eq:program} recovers any fixed rank-\(r\) target matrix \(M\in\mathbb R^{n\times n}\) uniquely with high probability from \(O(\mu nr\log n)\) random observations across the full range \(\mu r\le n\), with no condition on the nonzero singular values. Our proof constructs a full-sample dual certificate as a truncated sum of distinct-label U-statistics and pairs an auxiliary \(k\)-batch representation at each degree \(k\) with a moment order inversely proportional to \(k\). The precise hypotheses and main results are stated in Section~\ref{sec:setup}.

\subsection{Contributions and Proof Ideas}\label{sec:contrib}

Our main results and proof techniques for matrix completion divide into three parts:
\begin{enumerate}
  \item[(i)] \emph{Order-optimal exact recovery under standard incoherence.} Theorem~\ref{th:main} shows that for every fixed rank-\(r\) matrix \(M\in\mathbb R^{n\times n}\) with row- and column-space coherence bounded by \(\mu\), nuclear norm minimization \eqref{eq:program} recovers \(M\) uniquely with probability at least \(1-n^{-3}\) from \(m\ge C\mu nr\log(2n)\) random observations across \(\mu r\le n\), independently of the nonzero singular values (Rem.~\ref{rem:cond}). When \(\ell=n/(\mu r)\) is an integer with \(\mu r\le n\), a matching two-point lower bound on localized block matrices (Prop.~\ref{prop:lower}) shows that \(\Omega(\mu nr\log n)\) observations are necessary in the sparse regime \(\mu r\log n=o(n)\).
  \item[(ii)] \emph{Distinct-label U-statistic certificate and batch-moment pairing.} Rather than advancing across iterations via a single sequence of stagewise independent sampling operators as in golfing \citep{gross,recht2011,chen} or expanding powers of a single full-sample operator via combinatorial path counting \citep{candestao}, we construct a full-sample dual certificate as a truncated sum of ordered distinct-label U-statistics (Prop.~\ref{prop:batchrep}). Excluding repeated sample labels avoids factor-to-factor label collisions while preserving exact full-sample telescoping on the tangent space. At each fixed degree \(k\) separately, an auxiliary random permutation represents the degree-\(k\) term as a conditional expectation over \(k\) disjoint batches of size \(b_k=\lfloor m/k\rfloor\) drawn from the same sample. Pairing this batch size with the inverse-degree moment schedule \(s_k\asymp(\log n)/k\) of \citet[Sec.~3.6 and Cor.~3.5]{candestao} and iterating a single-batch noncommutative Rosenthal inequality \citep{jungezeng} in a normalized row, column, and entrywise \(\ell_{s_k}\) norm (extending the row/column Euclidean norm perspective of \citet{chen}) yields uniform contraction across degrees without introducing a \(\log(2\mu r)\) factor.
  \item[(iii)] \emph{Minimum-rank identifiability over finite and general fields.} Motivated by the trace inequality \eqref{eq:ff-bridge}, which links real subspace incoherence to coordinate support sizes, we introduce a support-scale parameter \(\mu_{\mathrm{alg}}\) that depends only on the dimensions and coordinate supports of subspaces of the row and column spaces, and hence is meaningful over any field (with \(\mu_{\mathrm{alg}}\le\mu\) over \(\mathbb R\)). Theorem~\ref{th:ff-main} shows that over any finite field \(\mathbb F_q\), \(m=O(\mu_{\mathrm{alg}}nr\log(n/\delta))\) random observations uniquely identify a fixed rank-\(r\) target among all matrices of rank at most \(r\) with probability at least \(1-\delta\), with constants independent of both \(q\) and \(\operatorname{char}(\mathbb F_q)\). Proposition~\ref{prop:ff-sharp} shows that \(\Omega(\mu_{\mathrm{alg}}nr\log n)\) observations are necessary on block-diagonal instances. The proof is purely algebraic, combining coordinate peeling with a polynomial zero-pattern bound \citep{ronyai}, and extends verbatim to arbitrary fields, including \(\mathbb R\) (Rem.~\ref{rem:arbitrary-field}). All proofs for this part are deferred to Appendix~\ref{sec:finite}.
\end{enumerate}

\subsection{Related Work}\label{sec:related}

\paragraph{Convex nuclear norm minimization.}
Studied for collaborative filtering in \citet{srebro2005} and closely analogous to \(\ell_1\) minimization in compressed sensing \citep{candestao2006}, nuclear norm minimization was proved to achieve exact low-rank recovery for Gaussian linear measurements \citep{rechtfazelparrilo2010} and for entrywise matrix completion \citep{candesrecht}. Table~\ref{tab:comparison} summarizes the main entrywise recovery guarantees for \eqref{eq:program} alongside our minimum-rank identifiability bounds over finite and general fields. \citet[Thm.~1.3]{candesrecht} initiated the dual-certificate analysis of \eqref{eq:program}, decoupling low-degree chaos sums via \citet{delapena1995} to obtain \(O(\max\{\mu_1^2,\mu^{1/2}\mu_1,\mu n^{1/4}\}nr\log n)\) recovery under standard subspace coherence \(\mu\) and joint coherence \(\mu_1\) (sharpening to \(O(\mu n^{6/5}r\log n)\) when \(r\le\mu^{-1}n^{1/5}\)). \citet[Thm.~1.2]{candestao} replaced the polynomial factor in \(n\) by polylogarithms, establishing \(O(\mu_{\mathrm{str}}^2 nr\log^6 n)\) recovery via combinatorial path counting under strong incoherence. \citet{gross} then introduced the iterative \emph{golfing scheme}, which \citet[Thm.~2 and Prop.~3]{recht2011} combined with operator Bernstein inequalities \citep{tropp} and a reduction from uniform sampling without replacement to independent sampling with replacement to obtain \(O(\max\{\mu,\mu_1^2\}nr\log^2 n)\). Because \(\mu_1^2\) can equal \(r\) even when \(\mu=1\) on block-diagonal matrices \citep[Sec.~II]{chen}, \citet[Thm.~1]{chen} removed \(\mu_1\) to prove \(O(\mu nr\log^2 n)\) recovery under standard incoherence alone, and \citet[Thm.~2]{dingchen} refined this bound to \(O(\mu nr\log n\log(2\mu r))\) via leave-one-out decoupling.

\begin{table}[t]
\centering
\footnotesize
\setlength{\tabcolsep}{8pt}
\renewcommand{\arraystretch}{1.22}
\begin{tabular}{@{}lll@{}}
\toprule
Reference & Incoherence & Sample size (order) \\
\midrule
\citet{candesrecht} & $\mu,\ \mu_1$ & $\max\{\mu_1^2,\mu^{1/2}\mu_1,\mu n^{1/4}\}nr\log n$ \\
\citet{candestao} & Strong ($\mu,\ \mu_{\mathrm{str}}$) & $\mu_{\mathrm{str}}^2 nr\log^6 n$ \\
\citet{recht2011} & $\mu,\ \mu_1$ & $\max\{\mu,\mu_1^2\}\,nr\log^2 n$ \\
\citet{chen} & Standard $\mu$ & $\mu nr\log^2 n$ \\
\citet{dingchen} & Standard $\mu$ & $\mu nr\log n\log(2\mu r)$ \\
\midrule
Theorem~\ref{th:main} & Standard $\mu$ & $\mu nr\log n$ \\
Theorem~\ref{th:ff-main}, Remark~\ref{rem:arbitrary-field} & $\mu_{\mathrm{alg}}$ (min-rank) & $\mu_{\mathrm{alg}} nr\log n$ \\
\bottomrule
\end{tabular}
\caption{Exact recovery guarantees for \eqref{eq:program} on \(n\times n\) matrices of rank \(r\) over \(\mathbb R\), alongside minimum-rank identifiability (\(\operatorname{rank} X\le r\)) over \(\mathbb F_q\) and general fields \(F\) (Thm.~\ref{th:ff-main}, Rem.~\ref{rem:arbitrary-field}), under standard uniform or Bernoulli random sampling (reporting \(n^2p\) for Bernoulli\((p)\)). Here \(\mu\), \(\mu_1:=(n/\sqrt r)\|UV^\top\|_{\ell_\infty}\), \(\mu_{\mathrm{str}}\) \citep{candestao}, and \(\mu_{\mathrm{alg}}:=n/(rL)\) (\(\le\mu\) on \(\mathbb R\), Sec.~\ref{sec:ff-support}) denote standard, joint, strong, and support coherence.}
\label{tab:comparison}
\end{table}

\paragraph{Nonconvex factorization and noisy completion.}
A parallel algorithmic literature studies spectral initialization and nonconvex low-rank methods, including trimmed SVD with Grassmannian optimization \citep{keshavan2010exact,keshavan2010noisy}, alternating minimization \citep{jain2013}, low-rank Burer--Monteiro factorization \citep{burermonteiro2003,sunluo2016}, benign nonconvex landscape guarantees for positive semidefinite matrix completion \citep{geleema2016}, and preconditioned ScaledGD, analyzed for matrix completion via its incoherence-projected variant ScaledPGD \citep[Alg.~3 and Thm.~8]{tongmachi2021}. Factorized methods store only \(n\times r\) factors and thus enjoy lower per-iteration memory and arithmetic cost than full-matrix semidefinite programming when \(n\) is large and the target rank \(r\) is given as input. In the classical recovery guarantees above \citep{keshavan2010exact,jain2013,sunluo2016,tongmachi2021}, sample-complexity bounds scale polynomially with the condition number \(\kappa=\sigma_1/\sigma_r\) (even when preconditioning removes \(\kappa\) from local iteration complexity, as in \citet{tongmachi2021}), and the alternating-minimization guarantee of \citet[Thm.~2.5]{jain2013} additionally depends logarithmically on the target accuracy \(\varepsilon\) rather than giving fixed-sample exact recovery. More recently, a preprint of \citet[Thms.~3.1 and~3.2]{cailuyou2026} states near-optimal bounds \(O(\mu nr\log n\log(n\kappa))\) and \(O(\mu nr\log n\log(2\mu r\kappa))\) for Riemannian gradient descent and Gauss--Newton initialized via a dedicated multiscale residual procedure, in which \(\kappa\) enters only logarithmically. Statistical guarantees for noisy matrix completion via restricted strong convexity, nuclear-norm penalization, and primal--dual leave-one-out arguments are developed in \citep{candesplan2010,koltchinskii2011,negahban2012,chenchi2020} (see Sec.~\ref{sec:discussion}). When graph side information is available, information-theoretically optimal sample complexities for completing block-structured matrices with social and item similarity graphs, together with an efficient algorithm attaining them, are established in \citet{zhang2021community,zhang2022matrix}.

\paragraph{Paper organization.}
Section~\ref{sec:setup} introduces our observation models and subspace incoherence condition, states Theorem~\ref{th:main}, and analyzes model matrix ensembles together with the two-point lower bound. Section~\ref{sec:certificate} explains the main probabilistic difficulty, records the dual-certificate conditions, constructs our distinct-label U-statistic certificate with its auxiliary batch representation, and motivates the choice of batch sizes and moment orders. Section~\ref{sec:degree} defines the scale-adapted residual norm \(L_s\), states the single-batch moment bound (Lemma~\ref{lem:batch}), and executes the backward conditional iteration to complete the proof of Theorem~\ref{th:main} modulo Lemma~\ref{lem:batch}. Section~\ref{sec:batchproof} proves Lemma~\ref{lem:batch}, and Section~\ref{sec:discussion} discusses theoretical implications, modeling boundaries, and open questions. Appendix~\ref{sec:transfers} records the sampling-model transfers, and Appendix~\ref{sec:finite} develops minimum-rank completion over finite and general fields.

\section{Problem Setup and Main Results}\label{sec:setup}

\subsection{Observation Model and Incoherence}\label{sec:prelim}\label{sec:ff-preview}
We begin by fixing matrix notation, specifying the random observation models, and stating the standard subspace incoherence condition. Write \([n]:=\{1,\ldots,n\}\), take all logarithms to be natural, and denote the standard basis vectors of \(\mathbb R^n\) by \(e_1,\ldots,e_n\) and the standard matrix units by \(E_{ij}=e_ie_j^\top\). Matrices in \(\mathbb R^{n\times n}\) are equipped with the Frobenius inner product \(\langle X,Y\rangle:=\tr(X^\top Y)\) and Frobenius norm \(\|X\|_F=\langle X,X\rangle^{1/2}\). We write \(\|X\|_{\op}\) for the spectral (operator) norm, \(\|X\|_*\) for the nuclear norm, and \(\|X\|_{S_s}:=(\sum_i\sigma_i(X)^s)^{1/s}\) for the unnormalized Schatten-\(s\) norm at any real \(s\ge1\), noting that \(\|X\|_{\op}\le\|X\|_{S_s}\). For a nonnegative integer \(k\), \((m)_k:=m(m-1)\cdots(m-k+1)\) denotes the falling factorial with \((m)_0:=1\), and an empty product of operators is the identity. Throughout the paper, \(M=U\Sigma V^\top\) denotes a compact singular value decomposition of a fixed rank-\(r\) target matrix \(M\in\mathbb R^{n\times n}\), so that \(U,V\in\mathbb R^{n\times r}\) have orthonormal columns, \(\Sigma=\operatorname{diag}(\sigma_1,\ldots,\sigma_r)\) with \(\sigma_1\ge\cdots\ge\sigma_r>0\), \(P=UU^\top\) and \(Q=VV^\top\) project orthogonally onto \(\operatorname{col}M\) and \(\operatorname{row}M\), and \(S=UV^\top\) denotes the polar factor.

We consider three standard random observation models on \([n]^2\): (a) \emph{uniform sampling with replacement}, which draws an ordered tuple \(\boldsymbol\omega=(\omega_1,\ldots,\omega_m)\) of \(m\) independent positions uniformly from \([n]^2\), (b) \emph{uniform sampling without replacement}, which draws a subset \(\Omega\subset[n]^2\) of \(m\) distinct positions uniformly among all \(\binom{n^2}{m}\) subsets, and (c) \emph{independent Bernoulli\((p)\) sampling}, which reveals each entry \((i,j)\in[n]^2\) independently with probability \(p\in[0,1]\). In all three models, the equality constraint in \eqref{eq:program} enforces \(X_{ij}=M_{ij}\) at every revealed position (repeated draws of the same position in the with-replacement model impose the same linear constraint).

Some hypothesis excluding concentration of \(M\) on a few coordinates is necessary under uniform sampling: if \(M=e_1e_1^\top\) has a single nonzero entry, random sampling misses that entry with high probability unless \(\Omega(n^2)\) positions are observed. Following \citet{candesrecht}, we measure how spread out an \(r\)-dimensional subspace \(L\subset\mathbb R^n\) is relative to the coordinate basis by its coherence
\[
  \mu(L)=\frac{n}{r}\max_{i\in[n]}\|P_L e_i\|_2^2 ,
\]
where \(P_L\) denotes the orthogonal projector onto \(L\). Our parameter \(\mu\) is an upper bound on both \(\mu(\operatorname{col}M)\) and \(\mu(\operatorname{row}M)\) (denoted by \(\mu_0\) in \citet{candestao}). Only the diagonal leverage scores \(P_{ii}=\|U^\top e_i\|_2^2\) and \(Q_{jj}=\|V^\top e_j\|_2^2\) enter this definition, with no additional off-diagonal bound on \(P\) or \(Q\) and no additional entrywise constraint on \(S=UV^\top\) beyond those implied by Cauchy--Schwarz. Observe also that if \(L\subset\mathbb R^n\) is an \(r\)-dimensional subspace obeying \(\max_i (P_L)_{ii}\le\mu r/n\), then \(P_D\preceq P_L\) for every nonzero subspace \(D\le L\), so taking traces yields
\begin{equation}\label{eq:ff-bridge}
 \dim D=\tr P_D
 =\sum_{i\in\operatorname{supp}D}(P_D)_{ii}
 \le\frac{\mu r}{n}|\operatorname{supp}D|,
\end{equation}
where \(\operatorname{supp}D=\{i\in[n]:v_i\ne0\text{ for some }v\in D\}\). Because the outer inequality \(|\operatorname{supp}D|/\dim D\ge n/(\mu r)\) involves only dimensions and coordinate supports, it carries over directly to vector spaces over arbitrary fields and motivates the support-scale condition studied in Appendix~\ref{sec:finite}.

\subsection{Exact Recovery Guarantee}\label{sec:mainresults}
Under standard subspace incoherence alone, nuclear norm minimization \eqref{eq:program} achieves exact recovery across the full range \(\mu r\le n\) as follows.

\begin{theorem}[Exact matrix completion under standard incoherence]\label{th:main}
Let \(n\ge2\) and let \(M=U\Sigma V^\top\in\mathbb R^{n\times n}\) be fixed, with positive rank \(r\) and compact singular value decomposition as above. Suppose that \(M\) obeys
\[
 \max_i\|U^\top e_i\|_2^2,\quad \max_j\|V^\top e_j\|_2^2
 \ \le a=\mu r/n,\qquad r/n\le a\le1.
\]
There is a positive numerical constant \(C\) such that, if \(m\ge C\mu nr\log(2n)\) positions are sampled independently and uniformly with replacement from \([n]^2\), then with probability at least \(1-n^{-3}\), \(M\) is the unique optimal solution to the nuclear norm minimization program \eqref{eq:program}. Write \(m_0=\lceil C\mu nr\log(2n)\rceil\). The same conclusion holds for uniform sampling without replacement whenever \(m\ge\min\{m_0,n^2\}\), and under independent Bernoulli\((p)\) sampling whenever \(p\ge\min\{1,C'\mu r\log(2n)/n\}\) for an absolute constant \(C'\).
\end{theorem}

\begin{remark}[Scope and interpretation of Theorem~\ref{th:main}]\label{rem:cond}
Two features of Theorem~\ref{th:main} deserve emphasis. First, the guarantee is nonasymptotic and holds for each deterministic target matrix \(M\) fixed prior to sampling (with probability taken solely over the random observation locations), while allowing \(r\) and \(\mu\) to vary arbitrarily with \(n\) subject to \(\mu r\le n\). Second, neither the program \eqref{eq:program} nor the sample-size condition involves the nonzero singular values \(\sigma_1,\ldots,\sigma_r\) or the condition number \(\kappa:=\sigma_1/\sigma_r\). Geometrically, this independence from \(\Sigma\) reflects the fact that the subdifferential \(\partial\|M\|_*\) depends on \(M\) solely through its polar factor \(S=UV^\top\) (Sec.~\ref{sec:finish}), and formulating \eqref{eq:program} requires no tuning parameters or prior knowledge of \(r\) and \(\mu\) (though the numerical conditioning of iterative solvers can still depend on \(\Sigma\)).
\end{remark}

\subsection{Examples and Sharpness}\label{sec:lower}
To illustrate what Theorem~\ref{th:main} yields as \(r\) grows with \(n\) and to clarify why its sample-size scaling is sharp on localized subspaces, we examine two matrix ensembles---one generic, one block-localized (compare \citet[Sec.~1.2]{candesrecht} and \citet[Sec.~1.5]{candestao}). First, in the \emph{random orthogonal model}, where the column and row spaces of \(M\) are independent uniformly distributed \(r\)-planes in \(\mathbb R^n\) (with arbitrary deterministic singular values \(\sigma_1,\ldots,\sigma_r\)), spherical concentration implies that with high probability \(\mu=O(1)\) throughout the growing-rank regime \(r\gtrsim\log n\), whereas \(\mu\asymp\log n\) with high probability when \(r\) is bounded. Theorem~\ref{th:main} therefore gives exact recovery from \(m=O(nr\log n)\) samples with high probability once \(r\gtrsim\log n\).

Second, to examine localized singular spaces, suppose \(\ell=n/(\mu r)\) is a positive integer (so \(r\ell=n/\mu\le n\)), choose \(r\) pairwise disjoint coordinate blocks \(B_1,\ldots,B_r\subset[n]\) of size \(\ell\), and let \(U=V\in\mathbb R^{n\times r}\) take the normalized block indicators \(\ell^{-1/2}\mathbf 1_{B_j}\) as columns. Every matrix \(M=U\Sigma V^\top\) has rank \(r\) and coherence \(\mu\). This construction is closely related to the positive-semidefinite block-diagonal example of \citet[Sec.~II]{chen}, which was introduced to show that standard subspace coherence can remain \(O(1)\) while bounds involving joint coherence scale quadratically in \(r\). Indeed, on the constant-coherence (\(\mu=1\)) partition \(n=r\ell\), the polar factor \(S=UU^\top\) is block-diagonal with nonzero entries \(1/\ell=r/n\), so the joint coherence parameter \(\mu_1:=(n/\sqrt r)\|UV^\top\|_{\ell_\infty}\) equals \(\sqrt r\), or \(\mu_1^2=r\) (and multiplying the disjoint block columns of \(U\) and \(V\) by arbitrary signs leaves \(|S_{ij}|\) and hence \(\mu_1\) unchanged). Beyond motivating our residual-norm normalizers in Section~\ref{sec:degree}, the same block construction yields a matching two-point lower bound at polynomial confidence.

\begin{proposition}[Two-point lower bound at polynomial confidence]\label{prop:lower}
Let \(n\ge2\), let \(p\in[0,1)\), and suppose \(\ell=n/(\mu r)\) is a positive integer with \(r\ell\le n\). There exist two fixed rank-\(r\) matrices \(M_+,M_-\in\mathbb R^{n\times n}\), each satisfying the coherence hypothesis of Theorem~\ref{th:main} with parameter \(\mu\), such that under independent Bernoulli\((p)\) sampling every estimator \(\widehat M\) (possibly randomized) obeys
\[
 \max_{\sigma\in\{+,-\}}\Prb_{M_\sigma}(\widehat M\ne M_\sigma)
 \ge (1-p)^\ell/2 .
\]
In particular, achieving worst-case error probability at most \(n^{-3}\) on \(\{M_+,M_-\}\) requires \(-\log(1-p)\ge (\mu r/n)(3\log n-\log 2)\), and hence expected sample size \(n^2p=\Omega(\mu nr\log n)\) throughout the sparse regime \(\mu r\log n=o(n)\).
\end{proposition}

\begin{proof}
With \(U=V\) constructed from \(r\) disjoint blocks of size \(\ell\) as above, set \(M_+=UV^\top\) and \(M_-=D_0UV^\top\), where \(D_0\) is diagonal with \(-1\) on one active row and \(+1\) elsewhere. Left multiplication by \(D_0\) preserves column orthonormality and row Euclidean norms, so \(M_+\) and \(M_-\) both have rank \(r\) and singular-space coherences equal to \(\mu\). The two matrices differ in precisely the \(\ell\) nonzero entries of that active row, all of which are missed under Bernoulli\((p)\) sampling with probability \((1-p)^\ell\).

Couple the two experiments using a common observation mask and common internal randomness for \(\widehat M\): on the event that all \(\ell\) differing entries are missed, the observed data under \(M_+\) and \(M_-\) coincide, so \(\widehat M\) produces identical outputs and must err on at least one of the two targets. Summing the two error probabilities and taking their maximum gives \((1-p)^\ell/2\). Setting \(x:=(\mu r/n)(3\log n-\log 2)\), the bound \((1-p)^\ell/2\le n^{-3}\) rearranges to \(-\log(1-p)\ge x\). When \(\mu r\log n=o(n)\), we have \(x=o(1)\) and \(p\ge 1-e^{-x}=x(1+o(1))\), giving \(n^2p=\Omega(\mu nr\log n)\).
\end{proof}

Thus the \(O(\mu nr\log n)\) sample size in Theorem~\ref{th:main} is order-optimal on this block family in the sparse regime \(\mu r\log n=o(n)\).

\section{Proof Overview and Certificate Construction}\label{sec:certificate}

\subsection{The Main Difficulty}\label{sec:difficulty}
Because uniform sampling without replacement and independent Bernoulli sampling follow from uniform sampling with replacement by standard coupling and Binomial tail bounds (proved in Lemma~\ref{lem:transfer} of Appendix~\ref{sec:transfers}), we focus throughout Sections~\ref{sec:certificate}--\ref{sec:batchproof} on an ordered sample \(\boldsymbol\omega=(\omega_1,\ldots,\omega_m)\) of \(m\ge C\mu nr\log(2n)\) positions drawn independently and uniformly with replacement from \([n]^2\).

To certify that \(M=U\Sigma V^\top\) is the unique minimizer of \eqref{eq:program}, convex duality asks for a matrix \(Y\) supported on the observed entries whose projection onto the tangent space \(T\) at \(M\) equals the polar factor \(S=UV^\top\) and whose normal projection onto \(T^\perp\) has spectral norm strictly below \(1\). Driving the tangent residual from \(S\) down to an inverse-polynomial tolerance requires iterating a centered residual-correction operator across \(K\asymp\log n\) steps, and the central probabilistic difficulty lies in reconciling full-sample efficiency with statistical independence across those steps:
\begin{itemize}
  \item \emph{Reusing the full sample at every step.} Forming a truncated Neumann series directly from the single full-sample empirical operator \(\overline R\) \citep{candestao} retains all \(m\) observations in every factor, at the price of repeated-sample collisions across factors of \((I_T-\PT\overline R|_T)^k\) that couple the random operators and must be untangled through combinatorial path expansions.
  \item \emph{Stagewise independent golfing.} Standard entrywise golfing analyses \citep{gross,recht2011,chen} instead advance the tangent residual through a sequence of \(K\asymp\log n\) stagewise independent sampling operators (such as equal-size sample batches in \citet{recht2011} or independent, possibly overlapping Bernoulli submasks in \citet{chen}, with adaptive batch sizes also considered in \citet{gross}). In these analyses, each stage typically receives on the order of \(m/K\) observations---even for the degree-\(1\) and low-degree components---and enforcing high-probability contraction stage by stage introduces an extra logarithmic factor in the resulting bound (reduced from \(\log n\) to \(\log(2\mu r)\) via leave-one-out decoupling in \citet{dingchen}, where this factor persists when \(\mu r\) grows polynomially with \(n\)).
\end{itemize}

Our proof resolves this tension in four steps, structured so that once a single-batch moment estimate (Lemma~\ref{lem:batch}) is granted, the recovery guarantee closes immediately:
\begin{enumerate}
  \item Section~\ref{sec:finish} shows via deterministic least-squares absorption (Lemma~\ref{lem:duality}) and a matrix Chernoff bound on \(T\) (Lemma~\ref{lem:cher}) that it suffices to construct an approximate certificate \(Y^{(0)}\) with tangent residual \(W_K\) obeying \eqref{eq:approxcert}.
  \item Section~\ref{sec:rep} defines \(Y^{(0)}=\sum_{k=1}^K Y_k\) as a sum of ordered \emph{distinct-label} U-statistics over the full sample \(\boldsymbol\omega\), eliminating repeated-label collisions while preserving exact telescoping \(\PT Y^{(0)}=S-W_K\), and represents each degree-\(k\) term via an auxiliary random permutation as a conditional expectation over \(k\) disjoint batches of size \(b_k=\lfloor m/k\rfloor\) (Prop.~\ref{prop:batchrep}).
  \item Section~\ref{sec:novelty} explains why pairing batch size \(b_k=\lfloor m/k\rfloor\) with moment order \(s_k=4K/k\) cancels the degree \(k\) simultaneously in the per-batch contraction ratio and in the Markov tail exponent.
  \item Section~\ref{sec:degree} introduces a scale-adapted tangent residual norm \(L_s\), states the single-batch moment contraction in that norm (Lemma~\ref{lem:batch}, proved in Sec.~\ref{sec:batchproof}), and iterates conditional expectations backwards across the \(k\) batches to establish \eqref{eq:approxcert} and Theorem~\ref{th:main}.
\end{enumerate}

\subsection{Dual Certificate Conditions}\label{sec:finish}
We first record the sufficient optimality conditions for \eqref{eq:program} following the classical duality framework \citep{candesrecht,candestao}. Write \(P=UU^\top,\ Q=VV^\top,\ S=UV^\top\). The tangent space at \(M\) is
\[
 T=\{UX^\top+YV^\top:X,Y\in\mathbb R^{n\times r}\}.
\]
A matrix \(Z\) belongs to \(T^\perp\) precisely when \(U^\top Z=0\) and \(ZV=0\), so the orthogonal projection \(\PN\) onto \(T^\perp\) and its complement \(\PT=I-\PN\) take the explicit forms
\begin{equation}\label{eq:projections}
 \PN Z=(I-P)Z(I-Q),\qquad \PT Z=PZ+ZQ-PZQ .
\end{equation}
In particular \(S\in T\), and \(\|\PN Z\|_{\op}\le\|Z\|_{\op}\) by the two-sided factorization. Associated to the \(t\)-th uniform draw \(\omega_t\in[n]^2\), define the unbiased single-sample operator \(R_t Z=n^2\langle E_{\omega_t},Z\rangle E_{\omega_t}\), which satisfies \(\E R_tZ=\sum_{ij}\langle E_{ij},Z\rangle E_{ij}=Z\) by Frobenius orthonormality of \(\{E_{ij}\}\). Set \(\overline R=m^{-1}\sum_{t=1}^m R_t\) for the full-sample empirical operator and \(A=\PT\overline R|_T:T\to T\) for its compression to the tangent space.

Rather than constructing an exact dual certificate directly, it suffices---once \(A\) is well-conditioned on \(T\)---to construct an \emph{approximate} certificate whose tangent residual is polynomially small and absorb that residual via a deterministic least-squares correction.

\begin{lemma}[Approximate dual certificate implies unique recovery]\label{lem:duality}
Suppose \(n\ge2\) and the sample \(\boldsymbol\omega\) satisfies \(\lambda_{\min}(A)\ge1/2\). If there exist a matrix \(Y^{(0)}\) supported on \(\{\omega_1,\ldots,\omega_m\}\) and a residual \(W\in T\) obeying
\[
 \PT Y^{(0)}=S-W,\qquad \|\PN Y^{(0)}\|_{\op}\le\frac13,\qquad \|W\|_F\le\frac18 n^{-3},
\]
then \(M\) is the unique optimal solution to the convex program \eqref{eq:program}.
\end{lemma}

\begin{proof}
Define \(Z=A^{-1}W\in T\) and set \(Y=Y^{(0)}+\overline RZ\). Both \(Y^{(0)}\) and \(\overline RZ\) vanish outside the observed positions, \(\PT Y=S-W+AZ=S\), and \(\|Z\|_F\le2\|W\|_F\). Writing \(N_{ij}\le m\) for the multiplicity of \((i,j)\) in \(\boldsymbol\omega\), we have \((\overline RZ)_{ij}=n^2N_{ij}Z_{ij}/m\), which we bound crudely by
\[
 \|\PN\overline R Z\|_{\op}\le \|\overline R Z\|_F
 \le n^2\|Z\|_F\le 2n^2(n^{-3}/8)=1/(4n).
\]
Thus \(\|\PN Y\|_{\op}\le1/3+1/(4n)<1\) for \(n\ge2\). Notice that on the assumed event this least-squares correction is purely deterministic, so any statistical dependence between \(A\) and \(W\) causes no difficulty.

Now let \(H\in\mathbb R^{n\times n}\) be any feasible perturbation for \eqref{eq:program}. Since \(H\) vanishes at every observed position, \(\langle Y,H\rangle=0\). Let \(F\) be the polar factor supported on the nonzero singular spaces of \(\PN H\) (taking \(F=0\) if \(\PN H=0\)). By \eqref{eq:projections}, the left and right singular spaces of \(F\) are orthogonal to those of \(U\) and \(V\), so \(F\in T^\perp\), \(\|F\|_{\op}\le1\), \(\langle F,\PN H\rangle=\|\PN H\|_*\), and \(\|S+F\|_{\op}\le1\). By nuclear/spectral norm duality together with \(\langle S,M\rangle=\tr\Sigma=\|M\|_*\) and \(\langle F,M\rangle=0\),
\begin{align*}
 \|M+H\|_* &\ge \langle S+F,M+H\rangle\\
 &=\|M\|_*+\langle S,\PT H\rangle+\|\PN H\|_*\\
 &=\|M\|_*-\langle\PN Y,\PN H\rangle+\|\PN H\|_*\\
 &\ge\|M\|_*+(1-\|\PN Y\|_{\op})\|\PN H\|_* ,
\end{align*}
where the third line uses \(0=\langle Y,H\rangle=\langle S,\PT H\rangle+\langle\PN Y,\PN H\rangle\). Because \(\|\PN Y\|_{\op}<1\), we have \(\|M+H\|_*>\|M\|_*\) whenever \(\PN H\ne0\). Conversely, if \(\PN H=0\), then \(H\in T\), and vanishing on the observed positions implies \(\overline RH=0\) and hence \(AH=0\), forcing \(H=0\) by invertibility of \(A\).
\end{proof}

Checking the conditioning hypothesis \(\lambda_{\min}(A)\ge1/2\) requires only a direct application of the matrix Chernoff bound.

\begin{lemma}[Conditioning of the tangent sampling operator]\label{lem:cher}
Under the hypotheses of Theorem~\ref{th:main} with \(C\ge96\), the tangent operator \(A=\PT\overline R|_T\) obeys \(\Prb\{\lambda_{\min}(A)\le1/2\}\le\frac14 n^{-3}\).
\end{lemma}

\begin{proof}
Writing \(v_{ij}=\PT E_{ij}\), orthogonality gives \(\langle E_{ij},Z\rangle=\langle v_{ij},Z\rangle\) for every \(Z\in T\), so we may represent \(A\) on the Frobenius Hilbert space \(T\) as the sum of independent positive semidefinite rank-one operators
\[
 A=\frac{n^2}{m}\sum_{t=1}^m v_{\omega_t}\otimes v_{\omega_t},
 \qquad (v\otimes v)Z=\langle v,Z\rangle v,
\]
with \(\E A=I_T\). By orthogonal projection and \eqref{eq:projections},
\[
 \|v_{ij}\|_F^2=\langle E_{ij},\PT E_{ij}\rangle
  =P_{ii}+Q_{jj}-P_{ii}Q_{jj}\le2a .
\]
Since \(v\otimes v\) has operator norm \(\|v\|_F^2\), each summand of \(A\) is bounded in spectral norm by \(\nu I_T\) with \(\nu:=2n^2a/m\). Applying the matrix Chernoff lower tail of \citet[Cor.~5.2 and Rem.~5.3]{tropp} at half the mean minimum eigenvalue and using \(n^2a=\mu nr\ge n\) together with \(C\ge96\) gives
\begin{equation}\label{eq:cher}
 \Prb\{\lambda_{\min}(A)\le1/2\}
 \le (\dim T)e^{-1/(8\nu)}
 \le n^2e^{-m/(16n^2a)}
 \le n^2(2n)^{-6}\le n^{-3}/4 ,
\end{equation}
completing the proof.
\end{proof}

Combining Lemma~\ref{lem:duality} and Lemma~\ref{lem:cher} via the union bound shows that, to establish the with-replacement recovery guarantee of Theorem~\ref{th:main} with failure probability at most \(\frac12 n^{-3}\), it suffices to exhibit an observation-supported matrix \(Y^{(0)}\) and a tangent residual \(W_K\in T\) satisfying
\begin{equation}\label{eq:approxcert}
 \PT Y^{(0)}=S-W_K,\qquad
 \|\PN Y^{(0)}\|_{\op}\le\frac13,\qquad
 \|W_K\|_F\le \frac18 n^{-3}
\end{equation}
simultaneously with probability at least \(1-\frac14 n^{-3}\). We next construct \(Y^{(0)}\) so that the first identity in \eqref{eq:approxcert} holds deterministically while each degree component admits an independent-batch representation.

\subsection{A Distinct-Label U-Statistic Certificate}\label{sec:rep}
To motivate our formula for \(Y^{(0)}\), view the tangent condition \(\PT Y^{(0)}\approx S\) as a successive residual-correction process on \(T\): replacing any tangent element \(Z\in T\) by its single-sample approximation \(R_t Z\) places it on the observed entry \(\omega_t\), while leaving a tangent-space discrepancy \(B_t Z\), where \(B_t:=I_T-\PT R_t|_T\) is a centered linear operator on \(T\). Iterating this step across ordered tuples of \emph{distinct} sample indices produces a family of full-sample U-statistics. Specifically, set \(W_0=S\), and for \(1\le k\le m\) define
\begin{align}
 W_k&=\frac1{(m)_k}\sum_{t_1,\ldots,t_k\ \mathrm{distinct}}B_{t_1}\cdots B_{t_k}S, \nonumber\\
 Y_k&=\frac1{(m)_k}\sum_{t_1,\ldots,t_k\ \mathrm{distinct}}R_{t_1}B_{t_2}\cdots B_{t_k}S . \label{eq:ustat}
\end{align}
For example, at the first two degrees \eqref{eq:ustat} reads \(Y_1=m^{-1}\sum_{t=1}^m R_t S\) and \(Y_2=[m(m-1)]^{-1}\sum_{u\ne v}R_u B_v S\). Note that \eqref{eq:ustat} forbids only repeated sample \emph{labels} \(t_1,\ldots,t_k\in[m]\), whereas the sampled \emph{positions} \(\omega_{t_1},\ldots,\omega_{t_k}\in[n]^2\) remain mutually independent draws and are free to coincide.

On the one hand, because every \(Y_k\) is defined symmetrically over the same full sample \(\boldsymbol\omega\), the tangent projections \(\PT Y_k\) telescope identically across degrees without sample splitting. On the other hand, fixing a single degree \(k\le m\) and setting \(b=\lfloor m/k\rfloor\), we may draw an auxiliary uniform permutation \(\pi\) of \([m]\) independently of \(\boldsymbol\omega\), partition the first \(kb\) elements of \(\pi\) into \(k\) disjoint ordered batches \(I_1,\ldots,I_k\) of size \(b\), and form the batch operators
\[
 \overline R_j=b^{-1}\sum_{t\in I_j}R_t,\quad D_j=\overline R_j-I,\quad
 \overline B_j=b^{-1}\sum_{t\in I_j}B_t=-\PT D_j|_T .
\]
The following proposition records both the exact telescoping of \eqref{eq:ustat} and its conditional representation as a product of independent batch averages.

\begin{proposition}[Telescoping and batch representation]\label{prop:batchrep}
For every \(1\le k\le m\), the matrix \(Y_k\) is supported on \(\{\omega_1,\ldots,\omega_m\}\) and obeys
\begin{equation}\label{eq:tel}
 \PT Y_k=W_{k-1}-W_k .
\end{equation}
In particular, for any truncation \(1\le K\le m\), the sum \(Y^{(0)}:=\sum_{k=1}^K Y_k\) satisfies \(\PT Y^{(0)}=S-W_K\). Furthermore, with \(b=\lfloor m/k\rfloor\ge1\) and disjoint batches \(I_1,\ldots,I_k\) generated by an independent uniform permutation \(\pi\) of \([m]\), we have the exact identities
\begin{align}
 W_k&=\E_\pi[\overline B_1\cdots\overline B_k S\mid\boldsymbol\omega],\nonumber\\
 \PN Y_k&=\E_\pi[\PN D_1\overline B_2\cdots\overline B_k S\mid\boldsymbol\omega].
 \label{eq:partition}
\end{align}
Consequently, for every norm \(N(\cdot)\) and every real exponent \(s\ge1\),
\begin{align}
 \E_{\boldsymbol\omega} N(W_k)^s
 &\le \E_\pi\!\left[\E_{\boldsymbol\omega}\big[N(\overline B_1\cdots\overline B_k S)^s\mid\pi\big]\right],\nonumber\\
 \E_{\boldsymbol\omega} N(\PN Y_k)^s
 &\le \E_\pi\!\left[\E_{\boldsymbol\omega}\big[N(\PN D_1\overline B_2\cdots\overline B_k S)^s\mid\pi\big]\right],
 \label{eq:jensen}
\end{align}
where, conditional on each fixed \(\pi\), the \(k\) batch triples \((\overline R_j,D_j,\overline B_j)_{1\le j\le k}\) depend on disjoint label sets and are mutually independent.
\end{proposition}

\begin{proof}
Each \(R_{t_1}\) outputs a scalar multiple of \(E_{\omega_{t_1}}\), so \(Y_k\) is supported on the observed entries. To verify \eqref{eq:tel}, fix any ordered \((k-1)\)-tuple \((t_2,\ldots,t_k)\) of distinct labels and put \(Z=B_{t_2}\cdots B_{t_k}S\in T\). Since \(Z\in T\), we have \(\PT R_{t_1}Z=Z-B_{t_1}Z\). As \(t_1\) ranges over the \(m-k+1\) labels outside \(\{t_2,\ldots,t_k\}\), the term \(Z\) occurs \(m-k+1\) times with weight \((m-k+1)/(m)_k=1/(m)_{k-1}\), while \(-B_{t_1}Z\) ranges over all ordered \(k\)-tuples of distinct labels with weight \(1/(m)_k\), giving \eqref{eq:tel}, and summing over \(1\le k\le K\) yields \(\PT Y^{(0)}=W_0-W_K=S-W_K\).

Next, fix any ordered \(k\)-tuple \((t_1,\ldots,t_k)\) of distinct labels. Under the uniform permutation \(\pi\), the tuple of positions \((\pi^{-1}(t_1),\ldots,\pi^{-1}(t_k))\) is uniform over \((m)_k\) ordered choices, and because \(I_1,\ldots,I_k\) are disjoint sets of size \(b\), exactly \(b^k\) choices place \(t_j\in I_j\) for every \(1\le j\le k\), which gives
\[
 \Prb_\pi(t_1\in I_1,\ldots,t_k\in I_k)=b^k/(m)_k .
\]
Expanding the noncommutative product \(\overline B_1\cdots\overline B_k S\) while preserving factor order assigns weight \(b^{-k}\) to each tuple \((t_1,\ldots,t_k)\in I_1\times\cdots\times I_k\) (automatically composed of distinct labels), so averaging over \(\pi\) conditional on \(\boldsymbol\omega\) cancels \(b^k\) and recovers \(W_k\). The second line of \eqref{eq:partition} follows identically once we note that \(\overline B_2\cdots\overline B_k S\in T\) is annihilated by \(\PN\), allowing us to replace \(\PN\overline R_1\) by \(\PN(\overline R_1-I)=\PN D_1\).

Finally, for any norm \(N\) and real \(s\ge1\), convexity of \(Z\mapsto N(Z)^s\) together with Jensen's inequality conditional on \(\boldsymbol\omega\) and Fubini's theorem gives \(\E_{\boldsymbol\omega}N(\E_\pi[G\mid\boldsymbol\omega])^s\le\E_{\boldsymbol\omega,\pi}N(G)^s=\E_\pi[\E_{\boldsymbol\omega}[N(G)^s\mid\pi]]\), establishing \eqref{eq:jensen}. Fixing \(\pi\) in the inner expectation freezes the disjoint label subsets \(I_1,\ldots,I_k\), rendering their sample operators independent.
\end{proof}

As a concrete finite-sample check on the noncommutative operator ordering and falling-factorial weights in \eqref{eq:ustat}--\eqref{eq:partition}, consider \(n=2\), \(U=(3,4)^\top/5\), and \(V=(5,12)^\top/13\) with the \(m=7\) ordered draws \(((1,1),(1,1),(2,2),(1,2),(1,1),(2,1),(2,2))\), which simultaneously exhibit repeated observed positions, leftover sample labels when \(b=\lfloor 7/k\rfloor\) (\(k=2,3\)), and noncommuting operators \(B_t\). Direct exact-arithmetic evaluation over all \(7!=5040\) permutations \(\pi\) confirms that both conditional batch expectations in \eqref{eq:partition} agree entrywise with \eqref{eq:ustat} and that \eqref{eq:tel} holds identically for \(k=1,2,3\).

\subsection{Independent Batches and Moment Selection}\label{sec:novelty}
Proposition~\ref{prop:batchrep} combines full-sample telescoping with step-by-step independence at each fixed degree, and its structure directly dictates our choice of moment orders in Section~\ref{sec:degree}. Unlike general U-statistic decoupling inequalities \citep[Thm.~1]{delapena1995}---which replace a degree-\(k\) U-statistic by \(k\) independent full-size copies of the sample at the price of degree-dependent constants \(C_k\)---the permutation identity \eqref{eq:partition} stays within the single sample \(\boldsymbol\omega\) with constant \(1\), trading that decoupling constant for a reduced batch size \(b_k=\lfloor m/k\rfloor\) (density \(h_k=b_k/n^2\approx m/(kn^2)\)). Because \(W_k\) and \(\PN Y_k\) depend on \(\boldsymbol\omega\) alone, this auxiliary partition can vary freely from one degree \(k\) to the next, and reversing the order of integration in \eqref{eq:jensen} restores independence across the \(k\) factors at each fixed \(k\).

In \citet[Sec.~3.6 and Cor.~3.5]{candestao}, degree-\(k\) terms of a Neumann expansion were bounded at moment orders \(j\) satisfying \(j(k+1)\asymp\log n\). Here we combine that inverse-degree moment schedule with the distinct-label batch representation \eqref{eq:partition}, setting \(b_k=\lfloor m/k\rfloor\) and \(s_k=4K/k\) with \(K\asymp\log n\). With this pairing, the degree \(k\) cancels in both the per-batch contraction ratio and the tail exponent:
\begin{enumerate}
  \item \emph{Uniform per-batch contraction.} As made precise in Lemma~\ref{lem:batch}, a single batch of density \(h_k\) contracts our residual norm in \(L^{s_k}\) once \(s_k a/h_k\) is small. Substituting \(s_k\asymp(\log n)/k\) and \(h_k\asymp m/(kn^2)\) gives
  \[
    \frac{s_k a}{h_k}\asymp\frac{((\log n)/k)\,(\mu r/n)}{m/(kn^2)}=\frac{\mu nr\log n}{m},
  \]
  which does not depend on \(k\): low-degree terms require higher moments (\(s_k\asymp\log n\)), which is compensated by each batch retaining a constant or large fraction of the \(m\) samples, whereas high-degree terms operate on smaller batches (\(b_k\asymp m/\log n\)) at bounded moment order (\(s_k=O(1)\)).
  \item \emph{Uniform tail exponent.} Converting the outermost batch from our tangent residual norm to the Schatten norm \(S_{s_k}\) pays a single dimensional factor of \(n\) inside the \(s_k\)-th moment: \(\E\|\PN Y_k\|_{\op}^{s_k}\le n\rho^{ks_k}\) for a constant per-batch contraction \(\rho<1/4\). Since \(ks_k=4K\asymp\log n\) is likewise independent of \(k\), Markov's inequality bounds \(\Prb\{\|\PN Y_k\|_{\op}>4^{-k}\}\) by \(n(4\rho)^{4K}\ll n^{-4}\) across all \(1\le k\le K\).
\end{enumerate}
We now formalize the residual norm that makes this single-batch contraction hold across all \(s\ge4\).

\section{Moment Bounds and Exact Recovery}\label{sec:degree}

This section combines the batch representation of Proposition~\ref{prop:batchrep} with a single-batch moment contraction to complete the proof of Theorem~\ref{th:main}. Throughout Section~\ref{sec:degree}, we temporarily assume the single-batch moment bound (Lemma~\ref{lem:batch}) and defer its proof to Section~\ref{sec:batchproof}.

\subsection{A Scale-Adapted Residual Norm}\label{sec:norm}
To iterate conditional \(L^s\) bounds across the \(k\) batches on the right-hand side of \eqref{eq:jensen}, controlling the spectral norm alone is insufficient: bounding the variance and jump terms generated by the next batch operator \(\PT D_j\) requires quantitative control over how mass is distributed across individual rows, columns, and entries of the current tangent residual \(Z\in T\). In earlier golfing analyses under standard incoherence, \citet{chen} tracked the maximum row and column Euclidean norms of the residual to avoid joint coherence assumptions. In a high-moment iteration, however, tracking only the maximum row Euclidean norm would ignore how many rows are large and lose dimensional factors when converting back to Schatten norms, so we instead aggregate the row lengths, column lengths, and individual entries simultaneously in \(\ell_s\).

To motivate the exact normalizers, test these three quantities on the polar factor \(S=UU^\top\) of the block-diagonal growing-rank model from Section~\ref{sec:lower} with \(n=r\ell\), \(\mu=1\), and \(a=1/\ell\): each of the \(n\) rows and columns of \(S\) has \(\ell\) nonzero entries of size \(a\) and Euclidean norm \(\sqrt{\ell a^2}=\sqrt a\), giving \(\ell_s\) row- and column-length norms \(n^{1/s}\sqrt a\), while the \(n\ell\) nonzero entries satisfy \((\sum_{ij}|S_{ij}|^s)^{1/s}=(n\ell a^s)^{1/s}=n^{1/s}a^{1-1/s}\) for every rank \(r\). Guided by this sharp example, let \(\rows(Z)\) and \(\cols(Z)\) denote the vectors of Euclidean row and column norms of \(Z\), and for real \(s\ge4\) define
\begin{equation}\label{eq:norm}
 L_s(Z)=\max\left\{
 \frac{\|\rows(Z)\|_{\ell_s}}{n^{1/s}\sqrt a},\
 \frac{\|\cols(Z)\|_{\ell_s}}{n^{1/s}\sqrt a},\
 \frac{\|Z\|_{\ell_s(\mathrm{entries})}}{n^{1/s}a^{1-1/s}}\right\}.
\end{equation}
In our single-batch analysis (Sec.~\ref{sec:batchproof}), the first two components of \(L_s(Z)\) control the row and column matrix variance sums of \(DZ\), whereas the third component controls the entrywise jump sums.

As our base case for the iteration, every matrix \(M\) satisfying the hypotheses of Theorem~\ref{th:main} has polar factor \(S=UV^\top\) obeying \(L_s(S)\le1\): indeed, \(SS^\top=P\) and \(S^\top S=Q\) imply that every row and column of \(S\) has Euclidean norm at most \(\sqrt a\), while
\[
 |S_{ij}|=|\langle U^\top e_i,V^\top e_j\rangle|\le a,\qquad
 \sum_{ij}|S_{ij}|^2=\tr(P)=r\le na,
\]
so \(\sum_{ij}|S_{ij}|^s\le a^{s-2}\sum_{ij}|S_{ij}|^2\le na^{s-1}\), and dividing by the three denominators in \eqref{eq:norm} yields \(L_s(S)\le1\) (with all three ratios equal to \(1\) on the block-diagonal family even as \(r\to\infty\)). We next state how a single random batch contracts \(L_s(Z)\) on the tangent space and maps \(L_s(Z)\) into the Schatten norm \(S_s\).

\subsection{The Single-Batch Moment Bound}\label{sec:singlebatch}
The sole probabilistic input needed for our backward iteration is the following single-batch moment bound, proved in Section~\ref{sec:batchproof}.

\begin{lemma}[Single-batch moment bounds]\label{lem:batch}
For \(b\) independent uniform entry observations, let \(D=b^{-1}\sum_{t=1}^b R_t-I\) and \(h=b/n^2\). For every fixed matrix \(Z\in\mathbb R^{n\times n}\) and every real \(s\ge4\), both
\[
 \big(\E L_s(\PT DZ)^s\big)^{1/s}
 \quad\text{and}\quad
 n^{-1/s}\big(\E\|DZ\|_{S_s}^s\big)^{1/s}
\]
are bounded by \(B_s(h)L_s(Z)\), where, for a universal constant \(c\),
\[
 B_s(h)=c\left(\sqrt{sa/h}+s(a/h)^{1-1/s}\right).
\]
\end{lemma}

\begin{remark}[Why the dimensional factor \(n^{1/s}\) enters only once]\label{rem:dim}
In bounding the \(k\)-fold products inside \eqref{eq:jensen}, we invoke the first bound of Lemma~\ref{lem:batch} at every interior batch \(\overline B_j=-\PT D_j|_T\) and reserve the second bound for the outermost factor \(D_1\), where passing to the Schatten norm \(S_s\) incurs a single factor of \(n^{1/s}\). Incurring \(n^{1/s}\) in the \(L^s\) norm at every factor would multiply the \(k\)-fold estimate by \(n^{k/s}\). At \(k=K\) (where \(s_K=4\)), offsetting an extra factor of \(n^{1/4}\) per batch would require polynomial oversampling and prevent the bound from closing at \(m=O(\mu nr\log n)\). Propagating the row, column, and entrywise \(\ell_s\) norms jointly inside \(L_s(\cdot)\) avoids this dimensional factor across all \(k-1\) interior steps.
\end{remark}

\subsection{Backward Conditional Iteration}\label{sec:contraction}
With Lemma~\ref{lem:batch} in hand, we now pair the batch sizes \(b_k=\lfloor m/k\rfloor\) with the moment orders \(s_k=4K/k\) and iterate conditional expectations backwards across the \(k\) batches to establish the approximate certificate event \eqref{eq:approxcert}.

\begin{proposition}[Existence of the approximate dual certificate]\label{prop:approxcert}
Assume Lemma~\ref{lem:batch}, let \(d\ge1\) be chosen so that \(c(d^{-1/2}+2d^{-3/4})\le1/64\) where \(c\) is the universal constant in Lemma~\ref{lem:batch}, and take \(C\ge\max\{88d,96\}\). Under the hypotheses of Theorem~\ref{th:main} with \(m\ge C\mu nr\log(2n)\) uniform draws with replacement and \(K=\lceil10\log(2n)\rceil\), the truncated U-statistic sum \(Y^{(0)}=\sum_{k=1}^K Y_k\) and residual \(W_K\) satisfy \eqref{eq:approxcert} with probability at least \(1-\frac14 n^{-3}\).
\end{proposition}

\begin{proof}
Set \(\rho=1/64\), and for each degree \(1\le k\le K\) define the parameters
\[
 s=s_k=4K/k,\qquad b=\lfloor m/k\rfloor,\qquad h_k=b/n^2 .
\]
(Notice that \(s_k\ge4\) need not be an integer, since Lemma~\ref{lem:batch} applies to all real \(s\ge4\).) Since \(n\ge2\), we have \(K\le11\log(2n)\) and \(n^2a=\mu nr\ge n\), whence \(m\ge88d\mu nr\log(2n)\ge8dn^2aK\ge2K\). Using \(\lfloor x\rfloor\ge x/2\) for \(x\ge2\), we obtain
\[
 h_k\ge\frac{m}{2kn^2}\ge \frac{4daK}{k}=das.
\]
Substituting \(a/h_k\le(ds)^{-1}\) into \(B_s(h_k)\) and using \(s\ge4\) together with \(s^{1/s}\le2\) gives the uniform contraction
\[
 B_s(h_k)\le c\{d^{-1/2}+s^{1/s}d^{-1+1/s}\}
            \le c(d^{-1/2}+2d^{-3/4})\le\rho .
\]

Now fix the permutation \(\pi\) in Proposition~\ref{prop:batchrep} and work backwards through its batches: put \(Z_{k+1}=S\) and \(Z_j=\overline B_j Z_{j+1}\) for \(j=k,\ldots,1\). Each \(Z_{j+1}\) lies in \(T\) and is measurable with respect to \(\mathcal F_{j+1}=\sigma(\pi,\{\omega_t:t\in I_{j+1}\cup\cdots\cup I_k\})\) (taking \(\mathcal F_{k+1}=\sigma(\pi)\)). Conditional on \(\mathcal F_{j+1}\), \(Z_{j+1}\) is fixed while batch \(I_j\) is fresh, so the first estimate of Lemma~\ref{lem:batch} gives
\[
 \E[L_s(Z_j)^s\mid\mathcal F_{j+1}]
     \le \rho^s L_s(Z_{j+1})^s.
\]
Iterating from \(j=k\) down to \(1\) and using \(L_s(S)\le1\) yields \(\E[L_s(Z_j)^s\mid\pi]\le\rho^{(k-j+1)s}\). At the outermost factor of \(\PN Y_k\), we use \(\|\PN D_1 Z_2\|_{\op}\le\|D_1 Z_2\|_{S_s}\) and apply the second estimate of Lemma~\ref{lem:batch} conditional on \((Z_2,\pi)\) (with \(Z_2=S\) when \(k=1\)) to find
\[
 \E[\|\PN D_1 Z_2\|_{\op}^s\mid Z_2,\pi]\le n\rho^s L_s(Z_2)^s.
\]
Taking expectations over \(Z_2\) and \(\pi\) and invoking \eqref{eq:jensen} transfers both bounds back to the full-sample U-statistics:
\begin{equation}\label{eq:iter}
 \E L_s(W_k)^s\le\rho^{ks},\qquad
 \E\|\PN Y_k\|_{\op}^s\le n\rho^{ks}.
\end{equation}

By Markov's inequality, \eqref{eq:iter}, and the identity \(ks_k=4K\), we obtain for every \(1\le k\le K\)
\begin{equation}\label{eq:ynormtail}
 \Prb\{\|\PN Y_k\|_{\op}>4^{-k}\}
 \le 4^{ks_k}\E\|\PN Y_k\|_{\op}^{s_k}\le n (4\rho)^{4K}.
\end{equation}
Meanwhile, for any matrix \(Z\), H\"older's inequality across its \(n\) row norms gives
\[
 \|Z\|_F=\|\rows(Z)\|_{\ell_2}
 \le n^{1/2-1/s}\|\rows(Z)\|_{\ell_s}\le\sqrt{na}\,L_s(Z),
\]
so at \(k=K\) (where \(s_K=4\)) Markov's inequality and \eqref{eq:iter} give
\[
 \Prb\{\|W_K\|_F>n^{-3}/8\}
 \le (8n^3\sqrt{na})^4\rho^{4K}
 \le 2^{12}n^{14}64^{-4K}.
\]
Since \(n\ge2\), one readily checks \(K\le11n\), \(40\log 16>100\), and \(40\log 64>160\). Summing \eqref{eq:ynormtail} over \(1\le k\le K\) therefore contributes at most \(11n^2(2n)^{-100}\le n^{-3}/8\), while the residual tail contributes at most \(2^{12}n^{14}(2n)^{-160}\le n^{-3}/8\). By the union bound (requiring no independence across degrees), with probability at least \(1-\frac14 n^{-3}\) we simultaneously have \(\|W_K\|_F\le n^{-3}/8\) and \(\|\PN Y^{(0)}\|_{\op}\le\sum_{k=1}^K 4^{-k}\le1/3\), while \(\PT Y^{(0)}=S-W_K\) holds deterministically by Proposition~\ref{prop:batchrep}.
\end{proof}

\subsection{Completion of the Recovery Proof}\label{sec:mainproof}
Combining the approximate certificate event of Proposition~\ref{prop:approxcert} with the duality and conditioning lemmas of Section~\ref{sec:finish} and the sampling-model transfers of Appendix~\ref{sec:transfers} completes the proof of our main theorem modulo Lemma~\ref{lem:batch}.

\medskip
\par\noindent{\bf Proof of Theorem~\ref{th:main} (assuming Lemma~\ref{lem:batch})\ }%
Fix \(C\ge\max\{88d,96\}\) as in Proposition~\ref{prop:approxcert}. For \(m\ge C\mu nr\log(2n)\) uniform draws with replacement, Proposition~\ref{prop:approxcert} and Lemma~\ref{lem:cher} ensure by the union bound that \eqref{eq:approxcert} and \(\lambda_{\min}(A)>1/2\) hold simultaneously with probability at least \(1-\frac12 n^{-3}\), on which event Lemma~\ref{lem:duality} certifies that \(M\) is the unique solution to \eqref{eq:program}. Finally, Lemma~\ref{lem:transfer} in Appendix~\ref{sec:transfers} transfers this \(1-\frac12 n^{-3}\) with-replacement guarantee to uniform sampling without replacement for \(m\ge\min\{m_0,n^2\}\) (with failure probability at most \(\frac12 n^{-3}\le n^{-3}\)) and to independent Bernoulli\((p)\) sampling with \(C'=4C\) (with failure probability at most \(n^{-3}\)).\hfill\BlackBox\par\vspace{2mm}

\section{Proof of the Single-Batch Bound}\label{sec:batchproof}

We now establish Lemma~\ref{lem:batch}. Fix a real exponent \(s\ge4\), a deterministic matrix \(Z\in\mathbb R^{n\times n}\), and a fresh batch of \(b\) independent uniform observations \(\omega_1,\ldots,\omega_b\in[n]^2\), and introduce the shorthand
\[
 R(Z)=\|\rows(Z)\|_{\ell_s},\qquad
 C(Z)=\|\cols(Z)\|_{\ell_s},\qquad
 J(Z)=\Big(\sum_{ij}|Z_{ij}|^s\Big)^{1/s}.
\]
Put \(d_R=n^{1/s}\sqrt a\), \(d_J=n^{1/s}a^{1-1/s}\), and \(L=L_s(Z)\), so that \(R(Z),C(Z)\le d_RL\) and \(J(Z)\le d_JL\). For a random scalar \(H\), write \([H]_s=(\E|H|^s)^{1/s}\). Throughout this section, \(c\) denotes an absolute positive constant that may change from line to line, and we track the target contraction factor
\[
 \beta=\sqrt{sa/h}+s(a/h)^{1-1/s},\qquad h=b/n^2 .
\]

\subsection{Rosenthal Inequality and Centering}\label{sec:rosenthal}
This subsection sets up the rectangular noncommutative Rosenthal inequality and its vector specialization in uncentered form, providing the moment tools used across Sections~\ref{sec:schatten-step} and~\ref{sec:tangent-step}. Our starting point is \citet[Thm.~0.4, (0.7)]{jungezeng}, which gives, for independent centered rectangular random matrices \(H_1,\ldots,H_b\),
\begin{align*}
 \big[\|\textstyle\sum_t H_t\|_{S_s}\big]_s
 &\le c\sqrt s
 \left\{\left\|\left(\textstyle\sum_t\E H_tH_t^\top\right)^{1/2}\right\|_{S_s}
       +\left\|\left(\textstyle\sum_t\E H_t^\top H_t\right)^{1/2}\right\|_{S_s}\right\}\\
 &\quad+c s\Big(\textstyle\sum_t\E\|H_t\|_{S_s}^s\Big)^{1/s}.
\end{align*}
To deduce this rectangular version from the self-adjoint statement, embed each \(H_t\) into the self-adjoint dilation \(\left(\begin{smallmatrix}0&H_t\\H_t^\top&0\end{smallmatrix}\right)\), whose square has diagonal blocks \(H_tH_t^\top\) and \(H_t^\top H_t\) and whose Schatten \(S_s\) norm to the \(s\)-th power equals \(2\|H_t\|_{S_s}^s\). Moreover, the conditional expectation in \citet{jungezeng} integrates out the scalar sample randomness while preserving the deterministic matrix algebra. Subalgebras generated by disjoint sets of sample labels are independent over that deterministic algebra because, for matrix-valued functions \(F,G\) depending on disjoint coordinate sets, classical independence factors every summand of \(\E(FG)_{ij}=\sum_\ell\E(F_{i\ell}G_{\ell j})\). Rescaling from normalized to unnormalized trace multiplies both sides by the same dimensional factor, so the displayed bound holds for all real \(s\ge4\) with an absolute constant \(c\).

To avoid computing centered covariances explicitly, observe that for any uncentered random matrix \(G\) and \(H=G-\E G\),
\[
 \E HH^\top=\E GG^\top-(\E G)(\E G)^\top
 \preceq \E GG^\top,\qquad
 [\|H\|_{S_s}]_s\le2[\|G\|_{S_s}]_s,
\]
together with the transposed relation \(\E H^\top H\preceq\E G^\top G\). Weyl monotonicity of eigenvalues on the positive semidefinite cone therefore allows us to replace \(\E H_tH_t^\top\) and \(\E H_t^\top H_t\) by \(\E G_tG_t^\top\) and \(\E G_t^\top G_t\) inside both variance terms, while the triangle and Jensen inequalities absorb centering into a factor of \(2\) in the jump term.

When bounding individual rows, columns, and entries of projected matrices in Section~\ref{sec:tangent-step}, we apply the vector specialization of this estimate. Given deterministic Euclidean vectors \(w_{uv}\), set \(G_t=h^{-1}w_{\omega_t}\) and view each vector as a single-column matrix: its \(S_s\) norm coincides with its Euclidean norm, one of the two variance terms reduces to a scalar, and the other obeys \(\|M_0^{1/2}\|_{S_s}\le(\tr M_0)^{1/2}\) for \(M_0\succeq0\) since \(s\ge2\). Since \(\sum_t\E\|G_t\|_2^q=h^{1-q}\sum_{uv}\|w_{uv}\|_2^q\) for \(q=2,s\), the preceding centering bounds yield
\begin{equation}\label{eq:hr}
 \Big[\Big\|\sum_t(G_t-\E G_t)\Big\|_2\Big]_s
 \le c\left\{\sqrt{s/h}\Big(\sum_{uv}\|w_{uv}\|_2^2\Big)^{1/2}
     +s h^{-1+1/s}\Big(\sum_{uv}\|w_{uv}\|_2^s\Big)^{1/s}\right\}.
\end{equation}
When \eqref{eq:hr} is applied to a given output coordinate, we call the two deterministic sums multiplying \(\sqrt{s/h}\) and \(sh^{-1+1/s}\) its \emph{variance} and \emph{jump} coefficients. Taking \(\ell_s\) norms across output coordinates commutes with expectation (\(\E\sum_i|H_i|^s=\sum_i\E|H_i|^s\), requiring no independence across coordinates), after which Minkowski's inequality bounds the combined output norm. The full matrix bound handles the terminal Schatten estimate in Section~\ref{sec:schatten-step}, while \eqref{eq:hr} handles the projected tangent components in Section~\ref{sec:tangent-step}.

\subsection{The Terminal Schatten-Norm Estimate}\label{sec:schatten-step}
This subsection proves the second assertion of Lemma~\ref{lem:batch}, controlling \(n^{-1/s}[\|DZ\|_{S_s}]_s\) for the outermost batch \(D_1\) in \eqref{eq:jensen}. Write \(X=DZ=\sum_{t=1}^b(G_t-\E G_t)\) with uncentered increments \(G_t=h^{-1}Z_{\omega_t}E_{\omega_t}\), which satisfy \(\sum_{t=1}^b\E G_t=(b/(hn^2))Z=Z\). Using \(E_{ij}E_{ij}^\top=e_i e_i^\top\) and \(E_{ij}^\top E_{ij}=e_j e_j^\top\), the two uncentered matrix variance sums are diagonal:
\[
 \sum_t\E G_tG_t^\top=h^{-1}\sum_{i=1}^n \|Z_{i,:}\|_2^2\,e_i e_i^\top,\qquad
 \sum_t\E G_t^\top G_t=h^{-1}\sum_{j=1}^n \|Z_{:,j}\|_2^2\,e_j e_j^\top,
\]
whose square roots have Schatten \(S_s\) norms \(h^{-1/2}R(Z)\) and \(h^{-1/2}C(Z)\), respectively. Meanwhile, since each \(E_{ij}\) has a single nonzero singular value equal to \(1\), the jump sum equals \(\sum_t\E\|G_t\|_{S_s}^s=bh^{-s}n^{-2}J(Z)^s=h^{1-s}J(Z)^s\). Substituting these three quantities into the centered Rosenthal bound gives
\[
 [\|X\|_{S_s}]_s\le c\left\{\sqrt{s/h}\,[R(Z)+C(Z)]
                   +s h^{-1+1/s}J(Z)\right\}.
\]
Dividing through by \(n^{1/s}\) and using \(R(Z),C(Z)\le n^{1/s}\sqrt a\,L\) and \(J(Z)\le n^{1/s}a^{1-1/s}L\) yields \(n^{-1/s}[\|DZ\|_{S_s}]_s\le c\beta L\), establishing the Schatten-norm assertion of Lemma~\ref{lem:batch}. We turn next to the interior tangent contraction \(\PT X\).

\subsection{Row, Column, and Entrywise Estimates}\label{sec:tangent-step}
This subsection decomposes \(\PT X=PX+XQ-PXQ\) for \(X=DZ\) and bounds the row, column, and entrywise \(\ell_s\) norms \(R,C,J\) of each piece separately. We first record two deterministic leverage identities for \(P\) and \(Q\). Let \(K_{iu}=|P_{iu}|^2\). Symmetry and idempotence \(P^2=P\) give \(\sum_uK_{iu}=P_{ii}\le a\) and \(\sum_iK_{iu}=P_{uu}\le a\), while Cauchy--Schwarz gives \(|P_{iu}|\le\sqrt{P_{ii}P_{uu}}\le a\), so
\begin{equation}\label{eq:projector-jump}
 \sum_i |P_{iu}|^s\le a^{s-2}\sum_i |P_{iu}|^2\le a^{s-1}.
\end{equation}
Likewise, for \(d=s/2\ge2\) and nonnegative scalars \(v_u\ge0\), H\"older's inequality with weights \(K_{iu}\) followed by the row- and column-sum bounds yields
\begin{equation}\label{eq:projector-var}
 \sum_i\Big(\sum_u K_{iu}v_u\Big)^d
 \le\sum_i\Big(\sum_u K_{iu}\Big)^{d-1}\sum_uK_{iu}v_u^d
 \le a^d\sum_u v_u^d .
\end{equation}
Both \eqref{eq:projector-jump} and \eqref{eq:projector-var} hold verbatim with \(Q\) in place of \(P\).

\paragraph{Row and column lengths.}
Write \(z_u=\|Z_{u,:}\|_2\). Note that \(PX\) mixes rows of \(X\) on the left whereas \(XQ\) acts within each row on the right, so the two row estimates use coherence in complementary ways. For row \(i\) of \(PX\) (viewed as a column vector), apply \eqref{eq:hr} with \(w_{uv}=P_{iu}Z_{uv}e_v\): its variance coefficient is \((\sum_u K_{iu}z_u^2)^{1/2}\), whose \(\ell_s\) norm over \(i\) is at most \(\sqrt a\,R(Z)\) by \eqref{eq:projector-var} with \(v_u=z_u^2\), while its jump norm over \(i\) obeys
\[
 \left(\sum_{iuv}|P_{iu}|^s|Z_{uv}|^s\right)^{1/s}
 \le a^{1-1/s}J(Z)
\]
by \eqref{eq:projector-jump}. For row \(i\) of \(XQ\), take \(w_{uv}=\mathbf{1}_{\{u=i\}}Z_{iv}Qe_v\): because \(\|Qe_v\|_2^2=Q_{vv}\le a\), the variance coefficient is bounded rowwise by \(\sqrt a\,z_i\), and summing the \(s\)-th powers of the jump coefficients over \(i\) gives at most \(a^{s/2}J(Z)^s\). Using \(a^{1-1/s}\le\sqrt a\) and the normalizer relation \(\sqrt a\,d_J/d_R=a^{1-1/s}\), both \(F=PX\) and \(F=XQ\) satisfy
\[
 \frac{[R(F)]_s}{d_R}
 \le c\left\{\sqrt{s/h}\,\sqrt a\,\frac{R(Z)}{d_R}
      +s h^{-1+1/s}\frac{\sqrt a\,J(Z)}{d_R}\right\}
 \le c\beta L ,
\]
and right multiplication by the orthogonal projector \(Q\) contracts every row Euclidean norm, giving \(R(PXQ)\le R(PX)\). Column lengths follow by exact transposition symmetry: transposition exchanges \(PX\) and \(XQ\) with \(X^\top P\) and \(QX^\top\), and because \(\omega_t^\top\) has the same uniform distribution as \(\omega_t\), applying the row bound to \(Z^\top\) (which swaps \((P,R)\) with \((Q,C)\) while fixing \(J\)) yields \([C(PX)]_s,[C(XQ)]_s\le c d_R\beta L\), while left multiplication by \(P\) gives \(C(PXQ)\le C(XQ)\).

\paragraph{Individual entries.}
For entry \((i,j)\) of \(PX\), applying \eqref{eq:hr} to the scalar weight \(w_{uv}=\mathbf{1}_{\{v=j\}}P_{iu}Z_{uj}\) and summing over \((i,j)\) bounds the variance and jump norms by
\begin{align*}
 \left(\sum_{ij}\Big(\sum_u K_{iu}|Z_{uj}|^2\Big)^{s/2}\right)^{1/s}
 &\le \sqrt a\,J(Z),\\
 \left(\sum_{iju}|P_{iu}|^s |Z_{uj}|^s\right)^{1/s}
 &\le a^{1-1/s}J(Z),
\end{align*}
via \eqref{eq:projector-var} columnwise and \eqref{eq:projector-jump} over \(i\). Dividing by \(d_J\) gives \([J(PX)]_s/d_J\le c\beta L\), and transposition symmetry again gives \([J(XQ)]_s/d_J\le c\beta L\).

For the doubly projected term \(PXQ\), rather than expanding a fresh stochastic sum, we exploit the deterministic flatness of rows in \(\operatorname{row}Q\): any row \(x\) of \(PXQ\) satisfies \(x=xQ\), so Cauchy--Schwarz gives \(|x_j|=|\langle x,Qe_j\rangle|\le\sqrt a\,\|x\|_2\) and hence
\[
 \sum_j|x_j|^s\le\|x\|_\infty^{s-2}\|x\|_2^2
   \le a^{s/2-1}\|x\|_2^s.
\]
(Notice that a vector constant on a single block of the model in Section~\ref{sec:lower} attains equality here, so this exponent of \(a\) is sharp.) Summing over all rows gives \(J(PXQ)\le a^{1/2-1/s}R(PXQ)\), and since \(a^{1/2-1/s}d_R=d_J\) identically, our row bound implies \([J(PXQ)]_s/d_J\le[R(PX)]_s/d_R\le c\beta L\).

\subsection{Combining the Estimates}\label{sec:synthesis}
We now assemble the row, column, and entrywise bounds from Section~\ref{sec:tangent-step} into the first assertion of Lemma~\ref{lem:batch} and note its conditional application. Combining the three pieces of \(\PT X=PX+XQ-PXQ\) via the triangle inequality for each norm \(R,C,J\) and Minkowski's inequality in \(L^s\) bounds each normalized component of \(\PT X\) by \(3c\beta L\). Bounding the \(s\)-th power of the maximum of three nonnegative random variables by the sum of their \(s\)-th powers gives \([L_s(\PT X)]_s\le 3^{1/s}\cdot 3c\beta L\), and absorbing numerical constants into \(c\) proves Lemma~\ref{lem:batch} for deterministic \(Z\). Finally, whenever \(Z\) is measurable with respect to a \(\sigma\)-algebra independent of the fresh batch (as in the backward filtration \(\mathcal F_{j+1}\) of Prop.~\ref{prop:approxcert}), conditioning fixes \(Z\) without altering the batch law, so both estimates of Lemma~\ref{lem:batch} hold conditionally.\hfill\BlackBox\par\vspace{2mm}

\section{Discussion}\label{sec:discussion}
Theorem~\ref{th:main} shows that standard row- and column-space incoherence alone suffices for nuclear norm minimization \eqref{eq:program} to achieve exact recovery from \(O(\mu nr\log n)\) random observations across the full range \(\mu r\le n\), without strong or joint coherence assumptions and without an extra \(\log(2\mu r)\) factor when \(r\) grows with \(n\). Comparing Theorem~\ref{th:main} with the algebraic analysis of Appendix~\ref{sec:finite} also clarifies the relationship between identifiability and convex computation. By Theorem~\ref{th:ff-main} and Remark~\ref{rem:arbitrary-field} (together with \eqref{eq:ff-bridge} over \(\mathbb R\)), subspace coordinate spread ensures that \(O(\mu nr\log n)\) random entries identify a fixed rank-\(r\) target uniquely among all matrices of rank at most \(r\) over both \(\mathbb R\) and \(\mathbb F_q\). Over \(\mathbb R\), nuclear norm minimization \eqref{eq:program} provides a tractable convex formulation whose exact-recovery sample requirement is independent of the nonzero singular values.

Several modeling boundaries of the present analysis should be noted. Our recovery guarantee treats noiseless equality-constrained observations, homogeneous uniform or Bernoulli sampling, square matrices (although our row, column, and rectangular Rosenthal estimates treat row and column spaces symmetrically and separately), and a fixed target matrix chosen prior to sampling. In addition, while the sample-size condition in Theorem~\ref{th:main} does not depend on the condition number \(\kappa=\sigma_1/\sigma_r\) and formulating \eqref{eq:program} requires no tuning parameters, solving full-matrix semidefinite programs at large \(n\) still incurs higher per-iteration memory cost than low-rank factorized methods and has numerical conditioning that can depend on the singular spectrum and target solver accuracy.

Two concrete questions emerge for further work. First, in noisy matrix completion \citep{candesplan2010,koltchinskii2011,negahban2012,chenchi2020}, including settings that exploit social and item similarity graphs as side information \citep{zhang2021community,zhang2022matrix}, absorbing the terminal tangent residual \(W_K\) can no longer rely on the crude deterministic Frobenius estimate on \(\overline R A^{-1}W_K\) used in Lemma~\ref{lem:duality}: an approximate dual certificate must also have controlled Frobenius norm on the observed support so that its inner product with observation noise remains commensurate with the noise level. Extending the distinct-label U-statistic certificate to noisy observations, rectangular dimensions \(n_1\times n_2\), and non-uniform leverage-weighted sampling is a natural next step. Second, over finite fields, worst-case minimum-rank completion is NP-hard even at target rank three \citep{peeters1996}, and, to our knowledge, whether polynomial-time recovery is possible under the support-scale condition and uniform or Bernoulli random observations at the \(O(\mu_{\mathrm{alg}}nr\log n)\) threshold over \(\mathbb F_q\) remains open.

\acks{We thank Shuyue Hu, Zhanhao Li, and Qianyi Wang for helpful discussions and support with Turing Agent \citep{turingagent2026}. The accompanying formal verification code is available at \url{https://github.com/AI45Lab/Cryptography/tree/main/matrix-completion}. An AI assistant contributed to the derivation and drafting of this manuscript. No external funding is declared.}

\appendix
\numberwithin{theorem}{section}
\numberwithin{equation}{section}

\section{Sampling Model Transfers}\label{sec:transfers}\label{sec:model-transfer}

For completeness, we record the standard coupling and Binomial concentration arguments (compare \citet[Sec.~8.1]{candestao} and \citet[Prop.~3]{recht2011}) that transfer exact recovery from uniform sampling with replacement to uniform sampling without replacement and independent Bernoulli sampling.

\begin{lemma}[Transfer to without-replacement and Bernoulli models]\label{lem:transfer}
Let \(N=n^2\) with \(n\ge2\), let \(a\in[r/n,1]\) and \(C\ge96\), and put \(m_0=\lceil Cn^2a\log(2n)\rceil\). Suppose that for every \(m\ge m_0\), \(M\) is the unique optimal solution to \eqref{eq:program} with probability at least \(1-\frac12 n^{-3}\) under \(m\) independent uniform draws with replacement. Then:
\begin{enumerate}
  \item Under uniform sampling without replacement of \(m\ge\min\{m_0,N\}\) distinct positions, \(M\) is the unique solution to \eqref{eq:program} with probability at least \(1-\frac12 n^{-3}\).
  \item Under independent Bernoulli\((p)\) sampling with \(p\ge\min\{1,4Ca\log(2n)\}\), \(M\) is the unique solution to \eqref{eq:program} with probability at least \(1-n^{-3}\).
\end{enumerate}
\end{lemma}

\begin{proof}
For the first claim, if \(m_0>N\), then \(m\ge\min\{m_0,N\}\) forces \(m=N\), where all entries are observed and uniqueness is trivial. If instead \(m_0\le m\le N\), draw \(m\) independent uniform positions with replacement and form their distinct support \(\Omega_0\), and conditional on \(\Omega_0\) adjoin \(m-|\Omega_0|\) positions chosen uniformly without replacement from \([n]^2\setminus\Omega_0\) to obtain a subset \(\Omega\subset[n]^2\) of cardinality \(m\). Because this two-stage procedure is invariant under all permutations of \([n]^2\), \(\Omega\) is uniformly distributed over all \(\binom{N}{m}\) subsets of size \(m\). Moreover, revealing additional entries of \(M\) only shrinks the feasible set of \eqref{eq:program} while keeping \(M\) feasible, so uniqueness on \(\Omega_0\) implies uniqueness on \(\Omega\), transferring the \(1-\frac12 n^{-3}\) bound.

For the second claim, let \(J\sim\mathrm{Bin}(N,p)\) denote the cardinality of the Bernoulli sample \(\Omega\), so that conditional on \(J=j\), \(\Omega\) is uniform over subsets of size \(j\). If \(p=1\), recovery is immediate. Otherwise \(p<1\) forces \(p\ge4Ca\log(2n)\). Writing \(\lambda=Np\) and \(u=Cn^2a\log(2n)\ge1\), we have \(\lambda\ge4u\ge2\lceil u\rceil=2m_0\). By the multiplicative Chernoff bound together with \(n^2a\ge n\) and \(C\ge96\),
\[
 \Prb(J<m_0)\le\Prb(J\le\lambda/2)\le e^{-\lambda/8}\le e^{-12n\log(2n)}\le \tfrac12 n^{-3}.
\]
Conditional on every \(J\ge m_0\), the first claim bounds the failure probability by \(\frac12 n^{-3}\), and summing the two error probabilities gives at most \(n^{-3}\).
\end{proof}

\section{Minimum-Rank Completion over Finite Fields}\label{sec:finite}

\subsection{Motivation and Relation to Real Incoherence}\label{sec:ff-motivation}
This appendix establishes the standalone minimum-rank identifiability theorem over arbitrary finite fields previewed in Sections~\ref{sec:contrib} and~\ref{sec:ff-preview}. Over \(\mathbb F_q\), minimum-rank matrix completion arises in network information theory, where the minrank of a partial matrix characterizes the optimal scalar linear index-code length in index coding with side information \citep{baryossef2011}, and random-observation completion has also been studied via linear-algebraic algorithms over \(\mathbb F_2\) \citep{saunderson2016} and message-passing methods over \(\mathbb F_q\) \citep{soleymani2023}. Conceptually, the subspace support condition developed below is related in spirit to the matroidal reconstructibility conditions of \citet{kiraly2015}, although their framework addresses generic completion on fixed observation masks over continuous fields whereas ours constrains the row and column spaces of a fixed target matrix. Whereas computing a minimum-rank completion over \(\mathbb F_q\) is NP-hard in the worst case even at target rank three \citep{peeters1996}, our goal here is purely information-theoretic: to determine how many random entries ensure that the true rank-\(r\) matrix \(M\) is the unique completion of rank at most \(r\).

Recall from \eqref{eq:ff-bridge} in Section~\ref{sec:prelim} that any \(r\)-dimensional real subspace \(L\subset\mathbb R^n\) of coherence at most \(\mu\) satisfies \(|\operatorname{supp}D|/\dim D\ge n/(\mu r)\) for every nonzero subspace \(D\le L\). Because this ratio involves only dimensions and coordinate supports, it transfers directly to vector spaces over \(\mathbb F_q\) (and arbitrary fields) without inner products or singular values. Our proof uses only linear-algebraic coordinate deletion and polynomial zero-pattern bounds, independently of the convex duality and moment arguments in Sections~\ref{sec:certificate}--\ref{sec:batchproof}. Specifically, we combine greedy coordinate peeling and distributed row/column bases with the zero-pattern bound of \citet{ronyai} \citep[compare][]{alonminrank} so that disagreement witnesses can be counted without enumerating elements of \(\mathbb F_q\), yielding sample-complexity constants independent of both \(q\) and \(\operatorname{char}(\mathbb F_q)\).

\subsection{Support Condition and Main Theorem}\label{sec:ff-support}
For a subspace \(D\) of a coordinate vector space, recall \(\operatorname{supp}D=\{i:v_i\ne0\text{ for some }v\in D\}\). Let \(q\) be a prime power, and for any nonzero subspace \(S\le\mathbb F_q^n\) define its coordinate support scale
\begin{equation}\label{eq:ff-scale}
 L(S)=\min_{0\ne D\le S}\frac{|\operatorname{supp}D|}{\dim D}.
\end{equation}
Since coordinate restriction to \(\operatorname{supp}D\) is injective, \(1\le L(S)\le n/\dim S\) (the upper bound coming from \(D=S\)). Given a matrix \(M\in\mathbb F_q^{n\times n}\) of rank \(r\ge1\), put
\[
 L=\min\{L(\operatorname{row}M),L(\operatorname{col}M)\},
 \qquad \mu_{\mathrm{alg}}=\frac{n}{rL},
\]
so that \(\mu_{\mathrm{alg}}\le\mu\) is equivalent to requiring \(|\operatorname{supp}D|\ge n\dim D/(\mu r)\) for every nonzero subspace \(D\) of \(\operatorname{row}M\) or \(\operatorname{col}M\). Imposing this condition across subspaces of all dimensions controls how many dimensions of rank can be lost when a set of rows or columns is deleted.

Each observation reveals a position \((i,j)\) together with its exact entry \(M_{ij}\). Let \(\Omega\subset[n]^2\) denote the set of distinct observed positions, and write \(N|_\Omega=M|_\Omega\) when \(N\) agrees with \(M\) on \(\Omega\).

\begin{theorem}[Fixed-target recovery over finite fields]\label{th:ff-main}
Let \(n\ge2\), let \(q\) be a prime power, and fix \(M\in\mathbb F_q^{n\times n}\) of rank \(r\ge1\) with support scale \(L\). For \(0<\delta<1\), set
\[
 m_0=\left\lceil\frac{64n^2}{L}\log\frac{2n}{\delta}\right\rceil.
\]
If \(m\ge m_0\) positions are sampled independently and uniformly with replacement, then with probability at least \(1-\delta\),
\begin{equation}\label{eq:ff-unique}
 \{N\in\mathbb F_q^{n\times n}:\operatorname{rank}N\le r,
                   \ N|_\Omega=M|_\Omega\}=\{M\}.
\end{equation}
The same conclusion holds for a uniform sample of \(m\ge\min\{n^2,m_0\}\) distinct positions, as well as under independent Bernoulli\((p)\) sampling whenever \(p=1\) or
\[
 -L\log(1-p)\ge64\log(2n/\delta).
\]
\end{theorem}

\begin{remark}\label{rem:ff-main}
Because \(M\) itself is feasible and has rank \(r\), \eqref{eq:ff-unique} asserts that \(M\) is the unique minimum-rank completion consistent with the observations. Only the row and column spaces of the target \(M\) are constrained, whereas competing matrices \(N\) need not obey any support condition, and all numerical constants are independent of both \(q\) and \(\operatorname{char}(\mathbb F_q)\). At \(\delta=n^{-3}\), using \(\log(2n/\delta)\le4\log(2n)\) shows that \(\lceil256\mu_{\mathrm{alg}}nr\log(2n)\rceil\) uniform draws suffice, matching the sampling order of Theorem~\ref{th:main}.
\end{remark}

\subsection{Distributed Bases and Witness Counting}\label{sec:ff-bases}\label{sec:ff-counting}
We first show that the support condition implies bounded rank loss under coordinate deletion and guarantees a well-spread distribution over row and column bases. For a rectangular matrix \(A\) and index sets \(I,J\), write \(A_{I,J}\) for the corresponding submatrix. By a \emph{row basis} of \(A\) we mean a set of row indices whose rows are linearly independent and span \(\operatorname{row}A\), and column bases are defined analogously.

\begin{lemma}[Rank loss and distributed bases]\label{lem:ff-bases}
Let \(A\) be an \(a\times c\) matrix of positive rank \(s\) over an arbitrary field, and suppose \(|\operatorname{supp}D|\ge\lambda\dim D\) for every \(D\le\operatorname{col}A\), where \(\lambda>0\). Then deleting any set \(E\) of rows lowers the rank of \(A\) by at most \(|E|/\lambda\). Moreover, there exists a probability distribution supported on at most \(a+1\) row bases of \(A\) under which every row index is selected with marginal probability at most \(1/\lambda\). Transposition yields the analogous statement for column bases under the support condition on \(\operatorname{row}A\).
\end{lemma}

\begin{proof}
Restricting \(\operatorname{col}A\) to the complement of \(E\) surjects onto the column space of the row-deleted matrix, and its kernel has dimension equal to the rank loss and is supported entirely on \(E\), which immediately gives the first claim.

To establish the second claim, assign arbitrary nonnegative real weights \(w_1,\ldots,w_a\) to the rows of \(A\), and form a greedy row basis \(I\) by scanning the rows in nondecreasing order of weight and adjoining each row that increases the span. For every threshold \(u\ge0\), the selected basis rows of weight at most \(u\) span all rows of weight at most \(u\), so applying the rank-loss bound to the complement of \(\{i:w_i\le u\}\) yields
\[
 |\{i\in I:w_i>u\}|
 =s-\operatorname{rank}A_{\{i:w_i\le u\},[c]}
 \le\lambda^{-1}|\{i:w_i>u\}|.
\]
Integrating over \(u\ge0\) gives \(\sum_{i\in I}w_i\le\lambda^{-1}\sum_i w_i\).

Now let \(\mathcal B\subset\mathbb R^a\) denote the convex hull of the indicator vectors of all row bases of \(A\), so that points of \(\mathcal B\) represent marginal inclusion-probability vectors of random row bases. We claim that \(\lambda^{-1}\mathbf1\in\mathcal B+\mathbb R^a_{\ge0}\). Were this false, strict hyperplane separation from the closed convex set \(\mathcal B+\mathbb R^a_{\ge0}\) would supply a linear functional \(w\in\mathbb R^a\) satisfying \(w\cdot(\lambda^{-1}\mathbf1)<\inf_{x\in\mathcal B+\mathbb R^a_{\ge0}} w\cdot x\). Presence of the nonnegative orthant forces \(w\in\mathbb R^a_{\ge0}\), contradicting the existence of a basis \(I\) of weight at most \(\lambda^{-1}\sum_i w_i\). Thus some point of \(\mathcal B\) is bounded coordinatewise by \(1/\lambda\), and Carath\'eodory's theorem expresses it as a convex combination of at most \(a+1\) basis indicators.
\end{proof}

We next construct a small deterministic family of disagreement witnesses covering all rank-\(\le r\) competitors \(N\ne M\). Fix the target \(M\) throughout, and write \(\Delta(N)=\{(i,j):N_{ij}\ne M_{ij}\}\). We call any nonempty subset of \(\Delta(N)\) a \emph{witness} for \(N\), noting that agreement with \(M\) on \(\Omega\) forces every witness for \(N\) to be disjoint from \(\Omega\). To count witness patterns without paying for field elements, we invoke the classical polynomial zero-pattern bound of \citet[Thm.~1.1]{ronyai}, whose short proof we include for completeness.

\begin{lemma}[Polynomial zero patterns]\label{lem:ff-zero}
Let \(f_1,\ldots,f_s\) be polynomials of degree at most \(D\) in \(k\) variables over a field \(F\). As \(z\) ranges over \(F^k\), the support sets \(\{i:f_i(z)\ne0\}\) take at most \(\binom{k+sD}{k}\) distinct values.
\end{lemma}

\begin{proof}
For each realized support \(T\), pick a point \(z_T\in F^k\) realizing \(T\) and form \(g_T=\prod_{i\in T}f_i\) (with \(g_\emptyset=1\)). Observe that \(g_S(z_T)\ne0\) if and only if \(S\subseteq T\). Ordering the realized sets by nondecreasing cardinality therefore makes the evaluation matrix \((g_S(z_T))\) triangular with nonzero diagonal, so the polynomials \(g_T\) are linearly independent in the space of \(k\)-variate polynomials of degree at most \(sD\), which has dimension \(\binom{k+sD}{k}\).
\end{proof}

\begin{proposition}[Counting disagreement witnesses]\label{prop:ff-witness}
Under the hypotheses of Theorem~\ref{th:ff-main}, there exists a family \(\mathcal W\) of subsets of \([n]^2\), determined prior to sampling, such that every \(N\ne M\) of rank at most \(r\) admits a witness \(W\in\mathcal W\). Every \(W\in\mathcal W\) has cardinality at least \(L/2\), and for each integer \(d\ge1\),
\begin{equation}\label{eq:ff-count}
 |\{W\in\mathcal W:|W|=d\}|\le(2n)^{53d/L}.
\end{equation}
\end{proposition}

\begin{proof}
\emph{Step 1: Restriction to a well-supported rectangle.}
Fix a competitor \(N\ne M\) with \(\operatorname{rank}N\le r\). A competitor may concentrate part of its rank on a few exceptional rows or columns, which we peel away greedily. Whenever deleting \(s\) rows or \(s\) columns lowers the current rank by \(k\ge1\) with \(s<Lk/2\), perform that deletion. Because the rank drops at each step, this process terminates within \(r\) steps at some surviving rectangle \(K=R\times C\). Write \(N'=N_{R,C}\) and put
\[
 b=\operatorname{rank}N',\qquad
 t=|[n]\setminus R|+|[n]\setminus C|,\qquad
 W=\Delta(N)\cap K,\quad d=|W|.
\]
Summing the deletion inequalities gives \(t\le L(\operatorname{rank}N-b)/2\le L(r-b)/2\). Moreover, whenever \(b>0\), both \(\operatorname{row}N'\) and \(\operatorname{col}N'\) have support scale at least \(L/2\) (otherwise a \(k\)-dimensional column or row subspace supported on \(s<Lk/2\) coordinates would allow one further deletion, contradicting termination).

Now draw a row basis \(I\) and a column basis \(J\) of \(M\) independently from the distributions supplied by Lemma~\ref{lem:ff-bases} with \(\lambda=L\) (note that both distributions depend on \(M\) alone). Factoring \(M=UV^\top\) with \(U,V\) of full column rank \(r\), we see that \(M_{I,J}=U_I V_J^\top\) is the product of two invertible \(r\times r\) matrices and hence has rank \(r\). Starting from \(M_{I,J}\), deleting the indices outside \(K\) and modifying every surviving entry where \(N\) disagrees with \(M\) yields a submatrix of \(N'\) of rank at most \(b\). Since each deleted row/column or altered entry reduces rank by at most one, writing \(H=|I\setminus R|+|J\setminus C|\) and \(G=|W\cap(I\times J)|\) gives \(r-b\le H+G\). Taking expectations via \(\E H\le t/L\) and \(\E G\le d/L^2\) (by independence of \(I\) and \(J\)), and substituting \(t\le L(r-b)/2\), we obtain
\begin{equation}\label{eq:ff-rankcost}
 r-b\le t/L+d/L^2,\qquad
 d\ge\tfrac12L^2(r-b),\qquad t\le d/L.
\end{equation}

If \(b<r\), then \(L\ge1\) and \eqref{eq:ff-rankcost} immediately give \(d/L\ge1/2\). If instead \(b=r\), no deletions occurred (\(K=[n]^2\)). Were \(d<L\), deleting every row containing a discrepancy would preserve \(\operatorname{rank}M=r\) by Lemma~\ref{lem:ff-bases}, so the common rows would span \(\operatorname{row}M\) and hence (as \(\operatorname{rank}N\le r\)) \(\operatorname{row}N\), forcing any nonzero row of \(N-M\) to lie in \(\operatorname{row}M\) and carry at least \(L\) nonzeros---a contradiction. Thus \(d\ge L\) when \(b=r\). Selecting one resulting witness \(W\) for each competitor \(N\ne M\) defines the family \(\mathcal W\).

\medskip\noindent
\emph{Step 2: Locating nearby bases for \(N'\).}
Set \(x=d/L\ge1/2\). Choosing row and column bases of \(N'\) from scratch would incur a combinatorial factor depending on \(r\) even when \(d\) is small, so we instead obtain bases of \(N'\) by perturbing target bases \((I,J)\) in at most \(6x\) indices per side. For independent \((I,J)\) as above, let \(Z\) count the entries of \(W\) lying in rows \(I\) plus those lying in columns \(J\) (counting intersections twice). By \eqref{eq:ff-rankcost},
\[
 \E(H+Z)\le t/L+2d/L\le3x,
\]
so we may fix a deterministic pair \((I,J)\) obeying \(H+Z\le3x\). Passing from \(M_{I,J}\) to \(N_{I\cap R,J\cap C}\) deletes \(H\) indices and alters at most \(Z\) entries, so \(h=\operatorname{rank}N_{I\cap R,J\cap C}\ge r-H-Z\), and an invertible \(h\times h\) minor then supplies \(h\) independent rows and \(h\) independent columns of \(N'\) contained in \(I\) and \(J\) (taking empty sets if \(h=0\)).

When \(b>0\), assign each row of \(N'\) a weight equal to the number of entries of \(W\) it contains (total weight \(d\)). Lemma~\ref{lem:ff-bases} applied to \(N'\) with \(\lambda=L/2\) furnishes a row basis of weight at most \(2d/L\), and weighting columns analogously furnishes a column basis of weight at most \(2d/L\). Extending the \(h\) minor rows and \(h\) minor columns to full bases \(I_*,J_*\) of \(N'\) from these two bases ensures
\[
 |I_*\mathbin{\triangle}I|,\ |J_*\mathbin{\triangle}J|
 \le(r-h)+(b-h)\le6x,
\]
while the union \((I_*\times C)\cup(R\times J_*)\) meets \(W\) in at most \(Z+4x\le7x\) positions. (If \(b=0\), take \(I_*=J_*=\emptyset\), and the same bounds follow from \(h=0\) and \(r\le3x\).)

\medskip\noindent
\emph{Step 3: From basis entries to polynomial zero patterns.}
We first count the combinatorial skeletons specifying the deleted indices, the bases \((I_*,J_*)\), and the locations of disagreements along those basis rows and columns: there are at most \(\lfloor x\rfloor\) deleted indices out of \(2n\), at most \((n+1)^2\) choices for \((I,J)\) from the support of Lemma~\ref{lem:ff-bases}, symmetric differences of size at most \(\lfloor 6x\rfloor\) on each side fixing \((I_*,J_*)\), and at most \(\lfloor 7x\rfloor\) changed entries in \((I_*\times C)\cup(R\times J_*)\). Encoding a subset of size at most \(s\) from \(v\) elements as an ordered word of length \(\lfloor s\rfloor\) over \(v+1\) symbols (padding with blanks) bounds the total number of skeletons by
\begin{equation}\label{eq:ff-encoding}
 (2n+1)^{\lfloor x\rfloor}(n+1)^2
 (n+1)^{2\lfloor6x\rfloor}(n^2+1)^{\lfloor7x\rfloor}
 \le(2n)^{32x},
\end{equation}
where the four factors are bounded in base \(2n\) with exponents \(2x,4x,12x,14x\) (using \(x\ge1/2\) for the second).

Fix one such combinatorial skeleton. Every unchanged entry in \((I_*\times C)\cup(R\times J_*)\) agrees with \(M\), leaving \(k\le7x\) altered entries that we view as indeterminates over \(\mathbb F_q\). Naively enumerating their assignments in \(\mathbb F_q^k\) would incur a factor of \(q^k\), making the count depend on the field size. To avoid paying this factor, we pass to polynomial zero patterns via Lemma~\ref{lem:ff-zero}.

Specifically, when \(b>0\), the \(b\times b\) core \(B=N'_{I_*,J_*}\) is invertible, and expressing every column of \(N'\) in the column basis \(J_*\) yields
\[
 N'_{ij}=N'_{i,J_*}B^{-1}N'_{I_*,j}\qquad((i,j)\in K).
\]
Clearing denominators in \(N'_{ij}-M_{ij}\) by \(\det B\) produces at most \(n^2\) polynomials
\[
 f_{ij}=N'_{i,J_*}\operatorname{adj}(B)N'_{I_*,j}-M_{ij}\det B
\]
in the \(k\) variables, each of degree at most \((b-1)+2=b+1\). At every valid assignment \(z\) of the \(k\) variables we have \(\det B(z)\ne0\), so the nonzero support pattern \(\{(i,j)\in K:f_{ij}(z)\ne0\}\) is exactly \(W\) (compare the graph minrank argument of \citet[Lemma~2.4]{alonminrank}). Since \(k\le n^2\) and \(b\le n\), Lemma~\ref{lem:ff-zero} bounds the number of witnesses \(W\) arising from a fixed skeleton by
\[
 \binom{k+n^2(b+1)}{k}\le(2n)^{3k}\le(2n)^{21x},
\]
using \(k+n^2(b+1)\le n^2(n+2)\le(2n)^3\) and \(\binom{a}{k}\le a^k\) for \(k\ge1\) (with the trivial bound \(1\) at \(k=0\), and similarly at \(b=0\) where \(N'=0\) fixes \(W\) uniquely). Multiplying this pattern bound by \eqref{eq:ff-encoding} yields \eqref{eq:ff-count}.
\end{proof}

\subsection{Recovery Guarantee}\label{sec:ff-sampling}
Combining Proposition~\ref{prop:ff-witness} with a union bound over witness sizes establishes Theorem~\ref{th:ff-main}.

\medskip
\par\noindent{\bf Proof of Theorem~\ref{th:ff-main}\ }%
Whenever \eqref{eq:ff-unique} fails, the sample \(\Omega\) must miss at least one witness \(W\in\mathcal W\). A fixed \(d\)-element set is missed by \(m\) independent uniform draws with probability \((1-d/n^2)^m\le e^{-md/n^2}\). Under without-replacement sampling, conditional on avoiding \(W\) across the first \(a\) draws, the \((a+1)\)-st draw avoids \(W\) with probability \(1-d/(n^2-a)\le1-d/n^2\), while under Bernoulli\((p)\) sampling the miss probability is \((1-p)^d\).

Setting aside the trivial full-observation cases, put \(\rho=m/n^2\) for both uniform models and \(\rho=-\log(1-p)\) for the Bernoulli model, so that \(\rho L\ge64\log(2n/\delta)\) by hypothesis. Taking a union bound over \(\mathcal W\) via Proposition~\ref{prop:ff-witness} bounds the failure probability by
\[
 \sum_{\substack{1\le d\le n^2\\d/L\ge1/2}}
 \exp\left[-\frac dL\{\rho L-53\log(2n)\}\right].
\]
Since \(\rho L-53\log(2n)\ge 11\log(2n)+64\log(1/\delta)\) and \(d/L\ge1/2\), each summand is at most \(\delta/n^2\), and summing over the at most \(n^2\) values of \(d\) completes the proof.\hfill\BlackBox\par\vspace{2mm}

\begin{remark}[Extension to arbitrary fields]\label{rem:arbitrary-field}
Although Theorem~\ref{th:ff-main} is stated over \(\mathbb F_q\), every step of its proof holds verbatim over an arbitrary field \(F\). Specifically, coordinate deletion and distributed bases (Lemma~\ref{lem:ff-bases}), invertible minors, adjugate polynomials, and the polynomial zero-pattern bound (Lemma~\ref{lem:ff-zero}) are valid over any field \(F\). Moreover, each disagreement witness \(W\) is a subset of the finite index grid \([n]^2\), and Lemma~\ref{lem:ff-zero} bounds the number of distinct nonzero support patterns as the \(k\) indeterminate basis entries range over \(F^k\) without requiring \(F\) to be finite, so Proposition~\ref{prop:ff-witness} constructs a finite witness family \(\mathcal W\subseteq 2^{[n]^2}\) satisfying \eqref{eq:ff-count} over any field \(F\), and the union bound above carries over unchanged. In particular, for any fixed rank-\(r\) matrix \(M\in\mathbb R^{n\times n}\) obeying the coherence condition of Theorem~\ref{th:main}, the trace bound \eqref{eq:ff-bridge} gives \(L\ge n/(\mu r)\) (\(\mu_{\mathrm{alg}}\le\mu\)), whence \(m\ge\lceil256\mu nr\log(2n)\rceil\) uniform observations (or the corresponding without-replacement and Bernoulli budgets) ensure with probability at least \(1-n^{-3}\) that \(M\) is the unique matrix in \(\mathbb R^{n\times n}\) of rank at most \(r\) agreeing with \(M\) on \(\Omega\).
\end{remark}

\subsection{Sharpness}\label{sec:ff-sharpness}
The block-diagonal construction of Section~\ref{sec:lower} also admits a purely algebraic counterpart over any finite field (including characteristic two), replacing sign flips by additive perturbations that keep the rank at most \(r\).

\begin{proposition}[Block-diagonal lower bound over finite fields]\label{prop:ff-sharp}
Let \(\ell,r\) be positive integers with \(r\ell\le n\). Over every finite field, there exists a fixed matrix \(M\) of rank \(r\) and support scale \(L=\ell\) such that the probability that \(M\) is the unique minimum-rank completion under Bernoulli\((p)\) sampling is at most
\begin{equation}\label{eq:ff-blocks}
 \left[1-(1-p)^\ell\right]^{nr}.
\end{equation}
\end{proposition}

\begin{proof}
Place \(r\) all-ones \(\ell\times\ell\) blocks along the diagonal on disjoint row and column index sets, and set all remaining entries to zero. The row space of \(M\) is spanned by the indicator vectors of the disjoint column blocks \(C_1,\ldots,C_r\): any \(k\)-dimensional subspace must project nontrivially onto at least \(k\) of these blocks and hence has coordinate support of size at least \(k\ell\), with equality attained at \(k=1\). By symmetry, \(L=\ell\).

For each \(i\in[n]\) and \(1\le j\le r\), the perturbation \(M+e_i\mathbf1_{C_j}^\top\) has row space contained in \(\operatorname{row}M\)---hence rank at most \(r\)---and differs from \(M\) exclusively on the \(\ell\)-element slice \(\{i\}\times C_j\). Unique recovery among rank-\(\le r\) matrices therefore requires \(\Omega\) to intersect all \(nr\) of these pairwise disjoint slices, which under Bernoulli\((p)\) sampling occurs with probability \(\left[1-(1-p)^\ell\right]^{nr}\).
\end{proof}

For \(p<1\), applying \(1-u\le e^{-u}\) to \eqref{eq:ff-blocks} shows that achieving success probability at least \(1-\delta\) requires
\[
 -\ell\log(1-p)\ge\log\left(\frac{nr}{-\log(1-\delta)}\right).
\]
At \(\delta=n^{-3}\) and \(\ell/\log n\to\infty\), this forces \(n^2p=\Omega((n^2/\ell)\log n)\), matching Theorem~\ref{th:ff-main}. Under uniform sampling with replacement, avoiding even a single fixed slice \(\{i\}\times C_j\) has probability \((1-\ell/n^2)^m\), so confidence \(1-n^{-3}\) likewise requires
\[
 m\ge\frac{3\log n}{-\log(1-\ell/n^2)}=\Omega\!\left(\frac{n^2}{\ell}\log n\right).
\]

\vskip 0.2in
\bibliography{references}

\end{document}